\documentclass[aps,prl,twocolumn,superscriptaddress,floatfix]{revtex4-2}
\usepackage{amsmath,amssymb,amsthm,bm,mathtools,booktabs,array,graphicx,float,hyperref}
\hypersetup{hidelinks}

\newcommand{\Tr}{\operatorname{Tr}}

\newcommand{\SO}{\mathrm{SO}}

\graphicspath{{figures/}}
\begin{document}
\title{Hidden SO(3) Symmetry Linking Loop-Current and Pair-Density-Wave Orders
on the Kagome Lattice}
\author{Xilin Feng}
\email{xlfeng@iphy.ac.cn}
\affiliation{Beijing National Laboratory for Condensed Matter Physics and
Institute of Physics, Chinese Academy of Sciences, Beijing 100190, China}
\author{Kun Jiang}
\email{jiangkun@iphy.ac.cn}
\affiliation{Beijing National Laboratory for Condensed Matter Physics and
Institute of Physics, Chinese Academy of Sciences, Beijing 100190, China}
\affiliation{School of Physical Sciences, University of Chinese Academy of
Sciences, Beijing 100049, China}
\author{Jiangping Hu}
\email{jphu@iphy.ac.cn}
\affiliation{Beijing National Laboratory for Condensed Matter Physics and
Institute of Physics, Chinese Academy of Sciences, Beijing 100190, China}
\affiliation{School of Physical Sciences, University of Chinese Academy of
Sciences, Beijing 100049, China}
\affiliation{New Cornerstone Science Laboratory, Institute of Physics, Chinese
Academy of Sciences, Beijing 100190, China}
\date{\today}
\begin{abstract}
We show that a hidden $\mathrm{SO}(3)$ symmetry unifies loop-current (LC) 
and pair-density-wave (PDW) orders on the kagome lattice. 
This symmetry originates from an exact microscopic pseudospin $\mathrm{SU}(2)$ 
symmetry in a two-orbital model. At each of the three ordering wavevectors 
of the $2\times2$ state, the LC order and the two quadratures of the 
interorbital PDW order form an $\mathrm{SO}(3)$ vector. 
Together, these vectors define a $3\times3$ order parameter $M$. 
A Ginzburg--Landau analysis yields a stable full-rank phase in which 
$\det M\neq0$ requires LC and chiral PDW order to coexist. 
Weak SO(3)-breaking anisotropy locks the LC orientation while preserving charge U(1) symmetry, 
allowing long-range chiral flux order and quasi-long-range PDW order 
to coexist at finite temperature. For vortices with fixed far-field chirality direction, 
the $\mathbb{Z}_2$ topology of the triple-$\mathbf Q$ chiral 
PDW order forces chirality to vanish 
somewhere within an odd-vorticity vortex, while even vorticity admits 
full-rank textures. When $M$ remains full rank throughout a vortex 
with vorticity $n$, the LC skyrmion number is 
$\mathcal{Q}_{\rm LC}=\operatorname{sgn}(\det M)\,n/2$. 
A full-rank doubly quantized PDW vortex can therefore accommodate 
an LC skyrmion with unit-magnitude topological charge.
\end{abstract}
\maketitle

\emph{Introduction.---}
The kagome metals $AV_3Sb_5$ ($A=$ K, Rb, Cs)
have attracted considerable interest for the
interplay between charge order and
superconductivity~\cite{Material01,Material02,Material03,
Material04,Material06,Material07,Ortiz2021,Material05,
Chen2021,Material08,Wang2023KagomeReview,
Li2023Unidirectional,Trsb09,Material09,Material10,
Wilson2024Review,Zhang2024,Ge2024HigherCharge,Xu2025Review}.
In particular, experimental signatures of
time-reversal-symmetry breaking and chiral
electronic responses~\cite{Yang2020AHE,
Jiang2021ChiralCharge,Trsb01,Trsb06,Trsb05,
PdwExperiment02,Yang2025ChiralOptical,TRSB2026,
ImagCDW2026}, together with observations of
spatially modulated superconductivity
\cite{PdwExperiment01,Deng2024ChiralPDW,
SurfacePDW2025,Yan2026PhaseSensitive},
motivate investigating the possible connection
between chiral flux phase (CFP) and
pair-density-wave (PDW) orders.
Although considerable progress has been made in
understanding the microscopic mechanisms underlying
the CFP and PDW~\cite{Agterberg2015,Feng2021,LcTheory02,
LcTheory01,Zhou2022,LcTheory03,LcTheory04,
LcTheory07,Wu2023,PdwTheory01,LcTheory05,
LcTheory06,LcTheory08,PdwTheory03,LiKimKee2024VHS,
PdwTheory02,PdwTheory04,LcTheory09,LcTheory10,
SoftLoop2026SC,zhan2026loop,liu2026genuine}, their intrinsic
relationship, particularly from the perspective
of symmetry, remains an open question.
Establishing a symmetry-based connection between
these two orders could provide a deeper understanding
of their interplay and the conditions governing
their coexistence or competition.

Symmetry-based approaches have long provided a powerful
framework for understanding seemingly distinct electronic
orders. A prominent example is the SO(5) theory,
which unifies antiferromagnetism and $d$-wave
superconductivity in cuprates~\cite{Zhang1997SO5,
Demler2004SO5}.
In a similar spirit, the connection between loop-current (LC)
order and superconductivity has been explored through
SU(2) gauge formulations and pseudospin SU(2) symmetries
~\cite{WenLee1996,LeeNagaosaNgWen1998,LeeWen2001,
KishineLeeWen2002,Yang1989,YangZhang1990SO4,
Nayak2000a,Nayak2000b,Pepin2023,Cuprate01,
Kee2008,Morice2018}.
These developments motivate the search for a microscopic
symmetry linking LC and PDW orders on the
kagome lattice.
However, establishing such a pseudospin symmetry on kagome lattices 
presents a distinct challenge: the staggered-sign construction of pseudospin
SU(2) symmetry in the single-orbital Hubbard model relies
on a bipartite lattice structure, whereas the triangular
loops of the kagome lattice frustrate this construction
~\cite{Zhai2005}.

In this work, we unify LC and PDW
orders on the kagome lattice
through a hidden pseudospin SU(2) symmetry,
which is realized exactly in a two-orbital model.
The triple-$\mathbf Q$ structure
of the $2\times2$ LC order and PDW then gives rise to three
pseudospin vectors forming a $3\times3$ matrix
order parameter $M$ with SO(3) symmetry.
A symmetry-based Ginzburg--Landau analysis
establishes a stable full-rank phase, in which
the nonzero determinant ($\det M \neq 0$) enforces the coexistence
of LC and chiral PDW orders.
A weak SO(3)-breaking term selects discrete
CFP orientations while preserving the continuous
PDW phase, allowing CFP long-range order and
PDW quasi-long-range order to coexist at finite
temperatures~\cite{MerminWagner1966,Berezinskii1971,
Kosterlitz1974,NelsonKosterlitz1977,Bkt01}. The triple-$\mathbf Q$ structure
also endows chiral PDW vortices with
$\mathbb Z_2$ topology~\cite{Mermin1979,
Agterberg2008,Berg2009,
Rosales2024,Kawamura1984}: odd vorticity necessarily
forces the PDW chirality to vanish somewhere
within the vortex texture, whereas even vorticity
admits full-rank configurations.
For nonvanishing PDW chirality, its orientational
skyrmion number satisfies $\mathcal Q_{\rm C}=n/2$,
where $n$ is the vorticity of the PDW vortex.
When the intertwined order parameter remains
full rank throughout the vortex texture,
the LC orientation carries a skyrmion
number $\mathcal Q_{\rm LC}=\chi_{\det}n/2$,
with $\chi_{\det}=\operatorname{sgn}(\det M)$.
Our results establish a unified symmetry-based
theory that reveals the intrinsic connection
between LC and PDW orders, encompassing both
their coexistence and their topological relationship.

\begin{figure}[t]
\includegraphics[width=\columnwidth]
{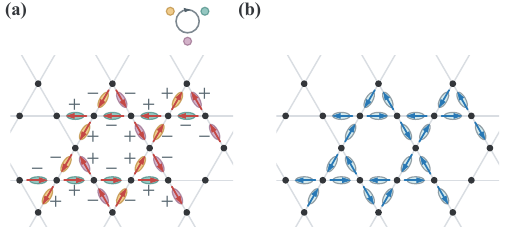}
\caption{
Triple-$\mathbf Q$ and single-mode
current and pairing patterns.
(a) The $2\times2$ CFP and corresponding
chiral PDW, composed of three ordering
modes with wave vectors $\mathbf Q_\alpha$.
Arrows indicate bond-current directions,
while colored ellipses represent
interorbital pairing with relative phases
separated by $2\pi/3$.
The $+$ and $-$ signs indicate the
sign modulation of the pairing
bond form factors.
(b) Translationally invariant Nagaosa
loop-current pattern and its uniform
pairing counterpart, associated with
a single $\Gamma$-mode pseudospin vector.
}
\label{fig:modes}
\end{figure}

\textit{Triple-$\mathbf Q$ pseudospin order parameter.---}
To unify LC and PDW orders on the kagome lattice, 
we establish a
connection between their order parameters through an
exact hidden pseudospin SU(2) symmetry, realized in
a two-orbital kagome model (see End Matter).
The $2\times2$ CFP shown in
Fig.~\ref{fig:modes}(a) consists of three independent
bond-current modes characterized by ordering wave
vectors $\mathbf Q_\alpha$ ($\alpha=1,2,3$)
and real bond form factors $S_\alpha(ij)$
(see Supplemental Sec.~II~\cite{SM}).
Linear combinations of these three bond-current modes
with independent amplitudes define a family of
$2\times2$ LC orders.
The hidden SU(2) symmetry connects each bond-current
mode to a corresponding PDW mode by relating the
bond-current operator to the two quadratures of an
interorbital spin-singlet bond-pairing operator.
Together, these operators form a pseudospin vector
$\boldsymbol T_{ij}$ transforming in the adjoint
representation of SU(2).
We then use the bond form factors $S_\alpha(ij)$
of these three bond-current modes to construct
the corresponding pseudospin vector operators,
$\boldsymbol{\mathcal N}_\alpha
=\frac18\sum_{\langle ij\rangle\in2\times2}
S_\alpha(ij)\boldsymbol T_{ij}$,
which constitute three copies of the adjoint
representation of the pseudospin SU(2).
Their expectation values define three pseudospin
order parameters,
$\boldsymbol N_\alpha\equiv
\langle\boldsymbol{\mathcal N}_\alpha\rangle
=(\operatorname{Re}\Delta_\alpha,
\operatorname{Im}\Delta_\alpha,L_\alpha)^T$,
where $\Delta_\alpha$ and $L_\alpha$ denote
the complex PDW and real LC order parameters
for $\mathbf Q_\alpha$, respectively.
Together, these vectors form a $3\times3$
matrix order parameter,
\begin{equation}
M=(\boldsymbol N_1,\boldsymbol N_2,\boldsymbol N_3)=
\begin{pmatrix}
\operatorname{Re}\Delta_1&
\operatorname{Re}\Delta_2&
\operatorname{Re}\Delta_3\\
\operatorname{Im}\Delta_1&
\operatorname{Im}\Delta_2&
\operatorname{Im}\Delta_3\\
L_1&L_2&L_3
\end{pmatrix}.
\label{eq:M}
\end{equation}
The pseudospin SU(2) symmetry acts on
all three vectors through the same SO(3)
rotation, $M\rightarrow RM$,
with $R\in\mathrm{SO}(3)$.

The significance of this triple-$\mathbf Q$
matrix order parameter becomes apparent by comparison with
the translationally invariant Nagaosa
state~\cite{OMN2000}, shown in
Fig.~\ref{fig:modes}(b), where the LC and
uniform pairing components form a single
pseudospin vector $\boldsymbol N_\Gamma$.
A pseudospin rotation can align
$\boldsymbol N_\Gamma$ entirely along the
current axis or within the pairing plane,
thereby eliminating either the pairing
or the LC component.
In contrast, the three pseudospin vectors
of the triple-$\mathbf Q$ order can be
linearly independent, allowing $M$ to attain
full rank.
Since $\det M=\boldsymbol L\cdot
(\operatorname{Re}\boldsymbol\Delta
\times\operatorname{Im}\boldsymbol\Delta)$,
the full-rank condition enforces the coexistence
of LC and chiral PDW orders.
The invariance of $\det M$ under SO(3)
rotations further implies that neither order
can be eliminated by a pseudospin rotation.

\emph{Ginzburg--Landau theory for
triple-$\mathbf Q$ order.---}
Having shown that full rank conditions
enforce the coexistence of LC
and chiral PDW, we now examine the energetic stability
of this intertwined state and the selection of
specific LC configurations.
To this end, we construct a
Ginzburg--Landau theory to investigate
its stability and response to weak
SO(3) symmetry breaking.
Introducing the Gram matrix
$G=M^TM$ and $Q=\operatorname{Tr}G$,
the uniform free energy up to
quartic order reads
\begin{equation}
\begin{aligned}
F_{\rm uni}={}&rQ+\lambda\det M
+uQ^2+v\operatorname{Tr}(G^2)\\
&+w\sum_\alpha G_{\alpha\alpha}^2
+\gamma_4\sum_\alpha L_\alpha^4.
\end{aligned}
\label{eq:GL}
\end{equation}
The first five terms exhaust the
independent local invariants up to
quartic order allowed by
SO(3) and lattice symmetries,
whereas the $\gamma_4$ term explicitly
breaks SO(3) while preserving
charge U(1)
(see Supplemental Sec.~II~\cite{SM}).
The cubic invariant takes the form
\begin{equation}
\det M=\boldsymbol L\cdot\boldsymbol C_{\rm P},
\qquad
\boldsymbol C_{\rm P}
=\operatorname{Re}\boldsymbol\Delta
\times\operatorname{Im}\boldsymbol\Delta,
\label{eq:locking}
\end{equation}
where $\boldsymbol C_{\rm P}$ denotes
the PDW chirality in the three-dimensional
$\mathbf Q$-mode space.
The determinant term energetically
couples the LC to the chiral PDW,
favoring their coexistence with
$\lambda\boldsymbol L\cdot
\boldsymbol C_{\rm P}<0$.

Minimizing the uniform free energy at
$\gamma_4=0$ with $v\geq0$, $v+w\geq0$,
and $c=3u+v+w>0$, we obtain an equal-amplitude
orthogonal state $M=mO$, with $O\in\mathrm O(3)$
and $\det O=-\operatorname{sgn}\lambda$.
For $\lambda\ne0$, this full-rank state is
energetically favored over the disordered state
when $r<r_c(0)=\lambda^2/(36c)$~\cite{SM}.
A weak SO(3)-breaking term
$\gamma_4>0$ shifts the minimum
of the uniform free energy from $M$
to a deformed full-rank order
$M'=\operatorname{diag}
(m_{\rm P},m_{\rm P},m_{\rm L})O$,
with $m_{\rm P},m_{\rm L}>0$.
Substituting $M'$ into the uniform
free energy, we obtain the
orientation-dependent contribution
$F_{\rm orient}
=\Gamma_{\rm ani}^{(0)}
\sum_\alpha\hat L_\alpha^4$,
up to an orientation-independent
constant, where
$\hat{\boldsymbol L}
=\boldsymbol L/|\boldsymbol L|$
is the LC orientation and
$\Gamma_{\rm ani}^{(0)}
=\gamma_4m_{\rm L}^4+
w(m_{\rm P}^2-m_{\rm L}^2)^2$.
For $\Gamma_{\rm ani}^{(0)}>0$,
the anisotropy selects eight
symmetry-related LC orientations
$\hat{\boldsymbol L}
=(\pm1,\pm1,\pm1)/\sqrt3$,
corresponding to the $D_{6a}$
CFP class identified in
Ref.~\cite{LcTheory02}.

\begin{figure}[t]
\includegraphics[width=\columnwidth]
{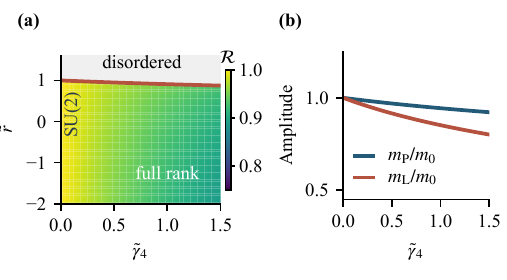}
\caption{
(a) Phase diagram
obtained by minimizing the uniform
Ginzburg--Landau free energy under a weak
SO(3)-breaking term, with
$|\lambda|=0.6$, $u=0.2$, $v=0.3$,
and $w=0.12$
(Supplemental Material~\cite{SM}).
The phase diagram is plotted against
the reduced SO(3)-breaking term
$\tilde\gamma_4=\gamma_4/c$
and quadratic coefficient
$\tilde r=r/r_c(0)$, where
$c=3u+v+w$ and
$r_c(0)=\lambda^2/(36c)$.
The color scale represents
$\mathcal R=\sqrt{3}\,\sigma_{\min}(M)/
\sqrt{\operatorname{Tr}(M^TM)}$,
where $\sigma_{\min}(M)$ denotes
the smallest singular value of $M$.
The red line marks the first-order
transition between the disordered
and full-rank phases.
(b) LC and PDW amplitudes
$m_{\rm L}$ and $m_{\rm P}$ versus
$\tilde\gamma_4$ at $r=0$,
normalized by $m_0=|\lambda|/(4c)$.
}
\label{fig:phase}
\end{figure}

To quantify the deformation of the
order parameter, we introduce
$\mathcal R=\sqrt{3}\,\sigma_{\min}(M)/
\sqrt{\operatorname{Tr}(M^TM)}$,
where $\sigma_{\min}(M)$ denotes
the smallest singular value of $M$.
The equal-amplitude orthogonal state
has $\mathcal R=1$, while
$\mathcal R>0$ signifies full rank.
As shown in Fig.~\ref{fig:phase}(a),
a first-order transition separates
the disordered phase from the
full-rank LC--PDW phase.
Importantly, the full-rank phase remains stable
under explicit SO(3) symmetry breaking
($\gamma_4>0$), despite the departure from
the equal-amplitude orthogonal configuration.
With increasing $\gamma_4$,
both the LC and PDW amplitudes
are suppressed, with $m_{\rm L}$
decreasing more rapidly than
$m_{\rm P}$, while both remain
finite [Fig.~\ref{fig:phase}(b)].
These results demonstrate that the full-rank
structure survives over a finite range of
SO(3)-breaking anisotropy.

\emph{Finite-temperature coexistence of CFP and PDW orders.---}
The uniform Ginzburg--Landau theory establishes
a stable full-rank LC--PDW state both in the
SO(3)-symmetric limit and under weak
SO(3)-breaking anisotropy.
In two dimensional systems, however, the Mermin--Wagner
theorem rules out finite-temperature long-range
order in the SO(3)-symmetric limit~\cite{MerminWagner1966}.
Weak SO(3)-breaking anisotropy selects discrete CFP orientations
while preserving charge U(1) symmetry.
We therefore investigate whether the competition
between thermal fluctuations and the SO(3)-breaking
anisotropy permits CFP long-range order to coexist
with PDW Berezinskii--Kosterlitz--Thouless (BKT)
quasi-long-range order at finite temperature.
To address this question, we incorporate
spatial variations of the order parameter
into the Ginzburg--Landau free energy,
\begin{equation}
F[M]=\int d^2x\left[
F_{\rm uni}+\frac K2\sum_{i=x,y}
\operatorname{Tr}\bigl((D_iM)^TD_iM\bigr)
\right].
\label{eq:spatial}
\end{equation}
where
$D_iM=\partial_iM-A_{{\rm em},i}J_zM$,
$J_z$ generates rotations of the two
PDW rows, and
$\boldsymbol A_{\rm em}
=(2e/\hbar)\boldsymbol A_{\rm phys}$
is the electromagnetic vector potential
in pair-phase units
(see Supplemental Sec.~IV~\cite{SM}).
At the exact SU(2)-symmetric point, the low-energy
order-parameter manifold is $\mathrm{SO}(3)$,
whose smooth orientational fluctuations are locally
described by an O(4) nonlinear sigma model.
Treating weak SO(3)-breaking anisotropy as a
perturbation, we derive the coupled one-loop
renormalization-group (RG) equations for the
orientational stiffness and the anisotropy
strength to examine whether the anisotropy
locks the LC orientation before orientational
fluctuations enter the strong-coupling
regime~\cite{SM},
\begin{equation}
\begin{aligned}
\frac{d\rho}{ds_{\rm RG}}
=-\frac{T}{4\pi}, \qquad
\frac{d\ln\Gamma_{\rm ani}}{ds_{\rm RG}}
=2-\frac{5T}{\pi\rho},
\end{aligned}
\label{eq:RG_frame}
\end{equation}
where $s_{\rm RG}=\ln(L/a_0)$
is the logarithmic coarse-graining scale,
$\rho$ is the running orientational stiffness,
and $\Gamma_{\rm ani}(s_{\rm RG})$
is the renormalized SO(3)-breaking anisotropy,
with the initial condition
$\Gamma_{\rm ani}(0)=
\Gamma_{\rm ani}^{(0)}$.
The first equation describes the
suppression of the orientational stiffness
by thermal fluctuations, yielding
a strong-fluctuation length
$\xi_{\rm SO(3)}\sim a_0\exp(4\pi\rho_0/T)$,
where $\rho_0=2Km^2$ is the bare
orientational stiffness.
The second equation captures the competition
between anisotropy-induced locking
and thermal orientational fluctuations.
When the LC orientation becomes locked
at a scale $L_{\rm match}\ll\xi_{\rm SO(3)}$,
the low-energy degrees of freedom consist of
eight discrete CFP configurations and a
PDW phase governed by a compact U(1) theory.
These results demonstrate that CFP long-range
order can coexist with PDW quasi-long-range order
at finite temperatures.
The corresponding phase-stiffness matching,
BKT renormalization-group analysis, and
domain-wall stability conditions are detailed
in Supplemental Secs.~IV--VI~\cite{SM}.

\emph{PDW vortices and loop-current
skyrmions.---}
Having established the conditions for finite-temperature
coexistence of CFP and PDW orders, we now examine
the topological constraints imposed by the full-rank
structure on PDW vortices.
For $\boldsymbol C_{\rm P}\ne0$, the two pairing
quadratures of the triple-$\mathbf Q$ PDW define,
after orthonormalization, an oriented two-frame
in the three-dimensional $\mathbf Q$-mode space.
The corresponding order-parameter space is the
Stiefel manifold $V_2(\mathbb R^3)\simeq\mathrm{SO}(3)$,
with fundamental group
$\pi_1[V_2(\mathbb R^3)]=\mathbb Z_2$
~\cite{Mermin1979,Kawamura1984}.
This topology distinguishes PDW vortices according
to the parity of their vorticity.
For a fixed far-field chirality direction,
odd-vorticity PDW vortices correspond to
noncontractible loops in the Stiefel manifold
$V_2(\mathbb R^3)$, requiring
$\boldsymbol C_{\rm P}$ to vanish somewhere
within the vortex and thereby reducing
the rank of $M$.
By contrast, even-vorticity vortices admit
continuous full-rank textures
(see Supplemental Sec.~VII~\cite{SM}).
For vortices with nonvanishing PDW chirality
throughout the texture, spatial variations of
the PDW two-frame define a geometric connection
whose curvature is determined by the skyrmion
density of the chirality orientation
$\hat{\boldsymbol n}_{\rm C}
=\boldsymbol C_{\rm P}/|\boldsymbol C_{\rm P}|$.
This geometric relation connects the PDW vorticity
$n$ to the chirality skyrmion number through
$\mathcal Q_{\rm C}=n/2$
(see Supplemental Sec.~VII~\cite{SM}).
The full-rank condition further requires
$\boldsymbol L\cdot\boldsymbol C_{\rm P}$ to retain
a fixed nonzero sign throughout the texture.
Consequently, the LC orientation
$\hat{\boldsymbol n}_{\rm LC}
=\boldsymbol L/|\boldsymbol L|$
is homotopic to $\chi_{\det}\hat{\boldsymbol n}_{\rm C}$,
where $\chi_{\det}=\operatorname{sgn}(\det M)$,
and their skyrmion numbers satisfy
\begin{equation}
\mathcal Q_{\rm LC}
=\chi_{\det}\mathcal Q_{\rm C}
=\chi_{\det}\frac n2.
\label{eq:QLC}
\end{equation}

\begin{figure}[t]
\includegraphics[width=\columnwidth]
{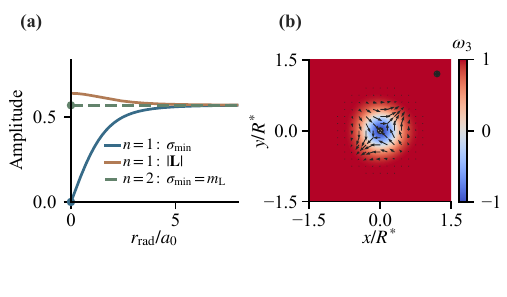}
\caption{
PDW vortex textures for
$r=-0.5$, $|\lambda|=0.6$,
$u=0.2$, $v=0.3$, $w=0.12$,
$K=1$, and $\gamma_4=0.03$.
(a) Radial profiles of the smallest singular
value $\sigma_{\min}(M)$ and the LC amplitude
$|\boldsymbol L|$ for an optimized $n=1$ vortex
with relaxed order-parameter amplitudes.
The dashed line indicates the constant
$\sigma_{\min}(M)=m_{\rm L}>0$ of the
full-rank $n=2$ variational texture
with fixed amplitudes.
(b) LC orientation texture of the full-rank
$n=2$ vortex, forming a skyrmion with
$\mathcal Q_{\rm LC}=1$.
The arrows and color scale represent
$(\omega_1,\omega_2)$ and $\omega_3$,
respectively, where $\boldsymbol\omega$
is the normalized LC orientation expressed
in a rotated $\mathbf Q$-mode basis.
$R^*$ denotes the optimized core radius
of the $n=2$ texture.
Details of the numerical calculations are
provided in the Supplemental Material~\cite{SM}.
}
\label{fig:vortices}
\end{figure}

To illustrate these topological properties, we examine
two representative vortex textures based on
Eq.~\eqref{eq:spatial}, as shown in
Fig.~\ref{fig:vortices}.
For $n=1$, optimization of a radial configuration
with relaxed PDW and LC amplitudes yields a vortex
with suppressed PDW amplitude and finite LC order
at its core, realizing the topologically required
rank reduction.
For $n=2$, we construct a full-rank variational
texture by optimizing the order-parameter
orientations at fixed amplitudes.
Consistent with Eq.~\eqref{eq:QLC}, the vorticity
is accommodated by an LC skyrmion with
$\mathcal Q_{\rm LC}=1$, characterized by
a reversal of the LC orientation at the
vortex core relative to its orientation
far from the core
[Fig.~\ref{fig:vortices}(b)].

\emph{Conclusion and discussion.---}
We develop an SO(3) theory that unifies
LC and PDW orders on the kagome lattice based on 
an exact hidden pseudospin SU(2)
symmetry realized in a two-orbital model.
The triple-$\mathbf Q$ structure allows for a
full-rank matrix order parameter that enforces
the coexistence of LC and chiral PDW orders.
Our Ginzburg--Landau analysis establishes
the stability of the full-rank state and
identifies the discrete CFP orientations selected
by weak SO(3)-breaking anisotropy.
The finite-temperature analysis further identifies
conditions for CFP long-range order to coexist
with PDW quasi-long-range order.
Beyond coexistence, the full-rank condition
establishes a topological connection between
PDW vortices and LC textures.
The $\mathbb Z_2$ topology of the chiral PDW
necessitates rank reduction for odd vorticity,
whereas even vorticity $n$ admits full-rank textures
with an LC skyrmion number
$\mathcal Q_{\rm LC}
=\chi_{\det}\mathcal Q_{\rm C}
=\chi_{\det}n/2$.

For $n=2$, our full-rank variational texture
exhibits an energy minimum at a finite core radius
$R^*\propto
\sqrt{\rho_s/\Gamma_{\rm ani}^{(0)}}$,
set by the competition between the PDW phase
stiffness and the LC orientational anisotropy
(see Supplemental Sec.~VIII~\cite{SM}).
Whether this texture is energetically favored
over rank-reducing vortices or two separated
$n=1$ vortices remains an open question,
particularly when unrestricted order-parameter
relaxation and electromagnetic screening
are included.

Experimentally, spatially resolved
phase-sensitive Josephson measurements
~\cite{Hamidian2016,Yan2026PhaseSensitive}
could reconstruct the PDW chirality
$\boldsymbol C_{\rm P}$ from the amplitudes
and relative phases of the three PDW components.
Such measurements could test the required
local vanishing of PDW chirality in
odd-vorticity vortices.
Combined with complementary probes sensitive
to orbital currents
~\cite{Trsb06,ImagCDW2026},
they could further test the topological
correspondence between PDW vorticity and
LC skyrmion number in full-rank
even-vorticity vortices.

\emph{Acknowledgments.---}We acknowledge support from the Ministry of Science and Technology (Grant
No.~2022YFA1403900), the National Natural Science Foundation of China (Grant
No.~NSFC-12494594), the Chinese Academy of Sciences Project for Young
Scientists in Basic Research (2022YSBR-048), and the New Cornerstone
Investigator Program. X.~F. acknowledges an International Young Scientist
Fellowship from the Institute of Physics, Chinese Academy of Sciences
(No.~202612).

\makeatletter\let\arxivaddcontentsline\addcontentsline\renewcommand{\addcontentsline}[3]{}\makeatother

\section{End Matter}
\makeatletter\let\addcontentsline\arxivaddcontentsline\makeatother

\setcounter{equation}{0}
\renewcommand{\theequation}{A\arabic{equation}}

\emph{Microscopic pseudospin symmetry and
triple-$\mathbf Q$ order.---}
We establish the microscopic symmetry underlying
the pseudospin vectors introduced in the main text.
Consider a two-orbital kagome Hamiltonian
$H=H_t+H_{\rm loc}$, with
\begin{equation}
\begin{aligned}
H_t={}&t\sum_{\langle ij\rangle,\sigma}
(a_{i\sigma}^\dagger a_{j\sigma}
-b_{i\sigma}^\dagger b_{j\sigma}
+\mathrm{H.c.}),\\
H_{\rm loc}={}&\sum_i\bigl[
U(D_{ia}+D_{ib})+U'n_{ia}n_{ib}\\
&-J_H\boldsymbol S_{ia}\cdot\boldsymbol S_{ib}
+J_P(P_{ia}^\dagger P_{ib}+\mathrm{H.c.})
-\mu n_i\bigr],
\end{aligned}
\label{eq:em_H}
\end{equation}
where $a_{i\sigma}$ and $b_{i\sigma}$ are electron
annihilation operators for the two orbitals.
For $o=a,b$, we define
$c_{ia\sigma}=a_{i\sigma}$,
$c_{ib\sigma}=b_{i\sigma}$,
$n_{io\sigma}=c_{io\sigma}^\dagger c_{io\sigma}$,
$n_{io}=\sum_\sigma n_{io\sigma}$,
$D_{io}=n_{io\uparrow}n_{io\downarrow}$,
$P_{io}=c_{io\downarrow}c_{io\uparrow}$,
and $n_i=n_{ia}+n_{ib}$.
Here $\boldsymbol S_{io}$ is the electron spin
operator in orbital $o$,
$U$ and $U'$ denote the intraorbital and
interorbital Coulomb interactions, respectively,
$J_H$ is the interorbital Hund coupling,
$J_P$ is the pair-hopping amplitude, and
$\mu$ is the chemical potential.

We introduce the pseudospin generators
\begin{equation}
\begin{aligned}
\eta^+={}&\sum_i
(a_{i\uparrow}^\dagger b_{i\downarrow}^\dagger
-a_{i\downarrow}^\dagger b_{i\uparrow}^\dagger),\\
\eta^-={}&(\eta^+)^\dagger,\qquad
\eta^z=\frac12\sum_i(n_i-2).
\end{aligned}
\label{eq:em_eta}
\end{equation}
These generators obey the SU(2) algebra,
$[\eta^+,\eta^-]=2\eta^z$ and
$[\eta^z,\eta^\pm]=\pm\eta^\pm$.
For $J_H=4(U+U')/3$ and
$\mu=(U+2U')/2$, they commute with the
Hamiltonian, $[H,\eta^{\pm,z}]=0$,
establishing an exact global pseudospin
SU(2) symmetry.

To establish the symmetry relation between
bond currents and pairing, we introduce the
interorbital spin-singlet bond-pairing operator
$P_{ij}^\dagger=
a_{i\uparrow}^\dagger b_{j\downarrow}^\dagger
-a_{i\downarrow}^\dagger b_{j\uparrow}^\dagger$
and its bond-antisymmetric combination
$Q_{ij}^\dagger=P_{ij}^\dagger-P_{ji}^\dagger$,
with $Q_{ij}=(Q_{ij}^\dagger)^\dagger$.
The corresponding bond pseudospin vector
$\boldsymbol T_{ij}$ has components
$T_{ij}^x=it(Q_{ij}^\dagger-Q_{ij})$,
$T_{ij}^y=t(Q_{ij}^\dagger+Q_{ij})$, and
$T_{ij}^z=it\sum_\sigma
(a_{i\sigma}^\dagger a_{j\sigma}
-b_{i\sigma}^\dagger b_{j\sigma}
-\mathrm{H.c.})$.
Direct evaluation of the commutators gives
\begin{equation}
[\eta^a,T_{ij}^b]
=i\epsilon_{abc}T_{ij}^c,
\qquad a,b,c=x,y,z,
\label{eq:em_algebra}
\end{equation}
where summation over $c$ is implied.
Thus, the two quadratures of interorbital
bond pairing and the bond-current operator
form a vector transforming in the adjoint
representation of SU(2).

To incorporate the triple-$\mathbf Q$ structure,
we project $\boldsymbol T_{ij}$ onto the three
bond modes introduced in the main text.
Writing the corresponding real bond form factors
as $S_{\ell\alpha}$, where $\ell$ labels directed
bonds within the $2\times2$ supercell and
$\alpha=1,2,3$ labels the ordering wave vectors
$\mathbf Q_\alpha$, we have $S^TS=8I_3$
(see Supplemental Sec.~II~\cite{SM}).
The projected operators
$\mathcal N_\alpha^a=
\frac18\sum_\ell S_{\ell\alpha}T_\ell^a$
inherit the transformation properties of
$\boldsymbol T_{ij}$,
\begin{equation}
[\eta^a,\mathcal N_\alpha^b]
=i\epsilon_{abc}\mathcal N_\alpha^c,
\qquad \alpha=1,2,3.
\label{eq:em_tripleQ}
\end{equation}
The three vector operators therefore constitute
three copies of the adjoint representation
of the same global SU(2) symmetry.
The resulting order-parameter matrix $M$ transforms
as $M\rightarrow RM$, with $R\in\mathrm{SO}(3)$.
Detailed derivations of the commutation relations
and the construction of the bond form factors
are provided in Supplemental Secs.~I
and II~\cite{SM}.

\clearpage
\onecolumngrid

\setcounter{page}{1}
\begin{center}
{\large\bfseries Supplemental Material for ``Hidden SO(3) Symmetry Linking Loop-Current and Pair-Density-Wave Orders
on the Kagome Lattice''}\par\vspace{1.0em}
Xilin Feng\textsuperscript{*}\par
{\small\itshape Beijing National Laboratory for Condensed Matter Physics and Institute of Physics,\par
Chinese Academy of Sciences, Beijing 100190, China}\par\vspace{0.8em}
Kun Jiang\textsuperscript{\dag}\par
{\small\itshape Beijing National Laboratory for Condensed Matter Physics and Institute of Physics,\par
Chinese Academy of Sciences, Beijing 100190, China and\par
School of Physical Sciences, University of Chinese Academy of Sciences, Beijing 100049, China}\par\vspace{0.8em}
Jiangping Hu\textsuperscript{\ddag}\par
{\small\itshape Beijing National Laboratory for Condensed Matter Physics and Institute of Physics,\par
Chinese Academy of Sciences, Beijing 100190, China\par
School of Physical Sciences, University of Chinese Academy of Sciences, Beijing 100049, China and\par
New Cornerstone Science Laboratory, Institute of Physics,\par
Chinese Academy of Sciences, Beijing 100190, China}\par\vspace{1.8em}
\end{center}
\small
\noindent This Supplemental Material provides detailed derivations
supporting the main text. We establish the exact hidden
pseudospin SU(2) symmetry and the triple-$\mathbf Q$
order-parameter representation, followed by the
Ginzburg--Landau theory, effective frame description,
finite-temperature renormalization-group analysis,
and PDW vortex topology.
The finite-temperature results are obtained within
the stated one-loop and dilute-defect approximations.
Unless otherwise specified, we follow the notation
of the main text, with $a_0$ denoting the short-distance
cutoff of the effective frame theory.
\setcounter{figure}{0}
\setcounter{equation}{0}
\setcounter{section}{0}
\appendix
\renewcommand{\theequation}{\thesection\arabic{equation}}
\renewcommand{\theHequation}{supp.\arabic{section}.\arabic{equation}}
\renewcommand{\theHfigure}{supp.\arabic{figure}}
\renewcommand{\thefigure}{S\arabic{figure}}
\setcounter{secnumdepth}{2}
\renewcommand{\thesection}{\Roman{section}}
\renewcommand{\thesubsection}{\thesection.\Alph{subsection}}
\begingroup
\makeatletter
\renewcommand*\l@section{\@dottedtocline{1}{0em}{5em}}
\renewcommand*\l@subsection{\@dottedtocline{2}{2em}{5em}}
\makeatother
\tableofcontents
\endgroup
\section{Exact electronic symmetry and bond multiplet}
This section establishes the exact pseudospin SU(2)
symmetry of a two-orbital kagome Hamiltonian and verifies
the transformation properties of its bond-current and
interorbital-pairing operators. Their projections onto the
three ordering modes give the vectors in Eq.~(1) of the main text.

The microscopic Hamiltonian is $H=H_t+H_{\rm loc}$,
with
\begin{align}
H_t={}&t\sum_{\langle ij\rangle,\sigma}
\left(a_{i\sigma}^\dagger a_{j\sigma}
-b_{i\sigma}^\dagger b_{j\sigma}
+\mathrm{H.c.}\right),\\
H_{\rm loc}={}&\sum_i\bigl[
U(D_{ia}+D_{ib})+U'n_{ia}n_{ib}
-J_H\mathbf S_{ia}\cdot\mathbf S_{ib}
\nonumber\\
&\qquad
+J_P(P_{ia}^\dagger P_{ib}+\mathrm{H.c.})
-\mu n_i\bigr],
\end{align}
where $a_{i\sigma}=c_{ia\sigma}$ and
$b_{i\sigma}=c_{ib\sigma}$ denote the annihilation
operators for the two orbitals.
We define
$P_{i\alpha}=c_{i\alpha\downarrow}c_{i\alpha\uparrow}$,
$D_{i\alpha}=n_{i\alpha\uparrow}n_{i\alpha\downarrow}$,
and $n_i=n_{ia}+n_{ib}$.

The local pseudospin generators are
\begin{align}
e_i^+&=
a_{i\uparrow}^\dagger b_{i\downarrow}^\dagger
-a_{i\downarrow}^\dagger b_{i\uparrow}^\dagger,\\
e_i^-&=(e_i^+)^\dagger,
\qquad
e_i^z=\frac{n_i-2}{2}.
\end{align}
The fermionic anticommutation relations give
\begin{equation}
[e_i^+,e_i^-]=2e_i^z,
\qquad
[e_i^z,e_i^\pm]=\pm e_i^\pm.
\end{equation}
The global generators are
$\eta^a=\sum_i e_i^a$, with $a=+,-,z$.

We first examine the local Hamiltonian.
The commutator $[H_{\rm loc},e_i^+]$ contains
coefficients proportional to
$J_H-4(U+U')/3$ and $2\mu-U-2U'$.
Both vanish when
\begin{equation}
J_H=\frac{4(U+U')}{3},
\qquad
\mu=\frac{U+2U'}{2}.
\end{equation}
The pair-hopping term commutes independently with
$e_i^+$, leaving $J_P$ unrestricted.
For the kinetic Hamiltonian, the opposite signs
of the two orbital hopping amplitudes ensure
the cancellation of the interorbital bond-pairing
terms generated by the commutator with $\eta^+$.
Consequently, $[H,\eta^+]=0$ holds on the kagome
lattice without requiring a bipartite sign structure.
Hermitian conjugation gives $[H,\eta^-]=0$, while
particle-number conservation implies
$[H,\eta^z]=0$.
Together, these relations establish the exact
global pseudospin SU(2) symmetry.

We next verify the transformation of the bond
pseudospin operator.
The Nambu spinors
\begin{equation}
\Psi_{i\uparrow}=
\begin{pmatrix}
a_{i\uparrow}\\ b_{i\downarrow}^\dagger
\end{pmatrix},
\qquad
\Psi_{i\downarrow}=
\begin{pmatrix}
a_{i\downarrow}\\ -b_{i\uparrow}^\dagger
\end{pmatrix}
\end{equation}
satisfy
\begin{equation}
[\eta^a,\Psi_{i\sigma}]
=-\frac{\tau^a}{2}\Psi_{i\sigma},
\qquad a=x,y,z.
\end{equation}
Applying the Leibniz rule to the bond operator
$\bm T_{ij}$ and using
$[\tau^a,\tau^b]=2i\epsilon_{abc}\tau^c$,
we obtain
\begin{equation}
[\eta^a,T_{ij}^b]
=i\epsilon_{abc}T_{ij}^c.
\end{equation}
Thus, the three bond operators transform
as an SU(2) adjoint representation.

To identify their physical content, we introduce
the interorbital spin-singlet bond-pairing operator
\begin{equation}
P_{ij}^\dagger=
a_{i\uparrow}^\dagger b_{j\downarrow}^\dagger
-a_{i\downarrow}^\dagger b_{j\uparrow}^\dagger
\end{equation}
and define
$Q_{ij}^\dagger=P_{ij}^\dagger-P_{ji}^\dagger$,
with $Q_{ij}=(Q_{ij}^\dagger)^\dagger$.
The transverse components are
\begin{equation}
T_{ij}^x=it(Q_{ij}^\dagger-Q_{ij}),
\qquad
T_{ij}^y=t(Q_{ij}^\dagger+Q_{ij}),
\end{equation}
while the longitudinal component is
\begin{equation}
T_{ij}^z=it\sum_\sigma
\left(
a_{i\sigma}^\dagger a_{j\sigma}
-a_{j\sigma}^\dagger a_{i\sigma}
-b_{i\sigma}^\dagger b_{j\sigma}
+b_{j\sigma}^\dagger b_{i\sigma}
\right).
\end{equation}
The transverse components describe the two
quadratures of interorbital bond pairing,
whereas the longitudinal component is
proportional to the Peierls charge-current
operator of the microscopic hopping Hamiltonian.

\section{Triple-$\mathbf Q$ representation and invariants}

This section establishes the spatial symmetry representation
of the triple-$\mathbf Q$ order parameters and classifies the
corresponding Ginzburg--Landau invariants. The analysis
focuses on the three-dimensional bond-mode subspace
used to construct Fig.~1 of the main text.

Let $\mathbf b_1$ and $\mathbf b_2$ denote the primitive
reciprocal lattice vectors. The three commensurate
ordering wave vectors are
\begin{equation}
\mathbf Q_1=\frac{\mathbf b_1}{2},\qquad
\mathbf Q_2=\frac{\mathbf b_2}{2},\qquad
\mathbf Q_3=\frac{\mathbf b_1+\mathbf b_2}{2}.
\end{equation}
They correspond to the three inequivalent $M$ points
of the kagome Brillouin zone and satisfy
$\mathbf Q_1+\mathbf Q_2+\mathbf Q_3
=\mathbf b_1+\mathbf b_2$.
Primitive translations act on the three mode amplitudes
through the matrices
\begin{equation}
D_1=\operatorname{diag}(-1,1,-1),\qquad
D_2=\operatorname{diag}(1,-1,-1).
\end{equation}
The corresponding bond-current patterns are linearly
independent and locally divergence-free within the
$2\times2$ supercell.

The lattice point-group operations act on these modes
through signed permutation matrices with determinant
$+1$, including the representation of spatial
reflections.
The three modes form separate columns of $M$, while
the global pseudospin SU(2) symmetry acts identically
on all columns through a common left $\SO(3)$ rotation.

Writing the rows of $M$ as
$\Re\bm\Delta$, $\Im\bm\Delta$, and $\bm L$, we obtain
\begin{equation}
\det M
=\bm L\cdot
(\Re\bm\Delta\times\Im\bm\Delta).
\end{equation}
Under time reversal,
$\bm L\mapsto-\bm L$ and
$\bm\Delta\mapsto-\bm\Delta^*$.
Both the LC orientation and the PDW chirality
$\Re\bm\Delta\times\Im\bm\Delta$ change sign,
leaving $\det M$ invariant.
A global charge U(1) transformation rotates the
two PDW quadratures through an $\SO(2)$ matrix
and also preserves the determinant.

\subsection{Real-space textures in Fig.~1 of the main text}

We first specify the bond-current and pairing patterns
illustrated in Fig.~1 of the main text.
The two panels provide representative configurations
for comparing the single-mode Nagaosa state with
the triple-$\mathbf Q$ CFP and chiral PDW.
Both configurations are constructed using the same
oriented nearest-neighbor bonds of the kagome lattice.

Figure~1(b) shows the translationally invariant
Nagaosa current pattern together with its
zero-momentum bond-pairing counterpart.
For the six directed bonds ordered as
$(AB,AB,AC,AC,BC,BC)$ within each primitive cell,
both components share the form factor
$(1,1,-1,-1,1,1)$.
They are therefore described by a single pseudospin
vector and constitute a rank-one order parameter.

For the triple-$\mathbf Q$ configuration in Fig.~1(a),
we label the primitive cells by integers $(m,n)$.
The three real bond form factors are
\begin{align}
S_1(m,n)&=(-1)^m(0,0,1,-1,0,0),\\
S_2(m,n)&=(-1)^n(1,-1,0,0,0,0),\\
S_3(m,n)&=(-1)^{m+n}(0,0,0,0,1,-1).
\end{align}
Let $S$ denote the $24\times3$ matrix formed by
these modes on the $2\times2$ supercell.
They satisfy
\begin{equation}
BS=0,\qquad S^TS=8I_3,
\end{equation}
where $B$ is the oriented bond-incidence matrix.
The first relation expresses local current conservation,
while the second establishes the orthogonality and
linear independence of the three modes.

The CFP pattern in Fig.~1(a) is constructed from
the LC amplitudes
$\bm L\propto(-1,1,1)^T$, giving the bond currents
\begin{equation}
j_b\propto\bigl[S(-1,1,1)^T\bigr]_b.
\end{equation}
Each of the 24 bonds carries a nonzero current
with equal magnitude.
The mode-specific bond currents and their superposition
are shown in Supplemental Fig.~\ref{fig:cfp_modes_supp}.

\begin{figure}[t]
\centering
\includegraphics[width=.90\textwidth]{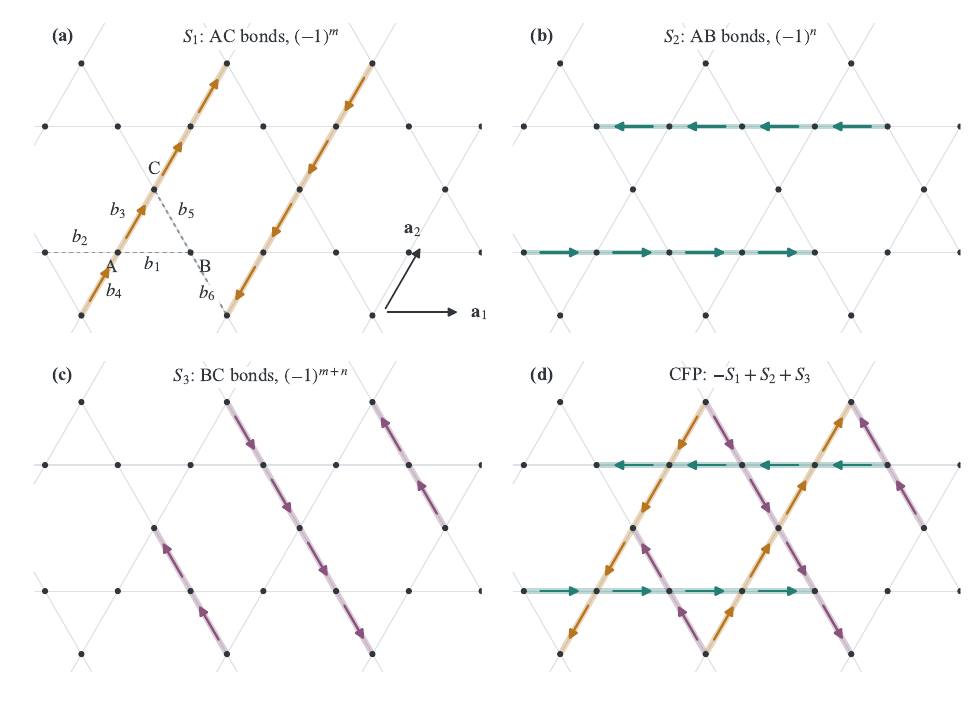}
\caption{Real-space decomposition of the $2\times2$ CFP current pattern.
The six coordinates of each $S_\alpha(m,n)$ follow the directed-bond order
$A_{mn}\!\to B_{mn}$, $A_{mn}\!\to B_{m-1,n}$,
$A_{mn}\!\to C_{mn}$, $A_{mn}\!\to C_{m,n-1}$,
$B_{mn}\!\to C_{mn}$, and $B_{mn}\!\to C_{m+1,n-1}$.
The labels $b_1,\ldots,b_6$ in (a) identify these six coordinates
of $S_1(0,0)=(0,0,1,-1,0,0)$ in order. The zero-current bonds
$b_1,b_2,b_5,b_6$ are gray dashed and carry no arrows.
(a)--(c) The three bond modes $S_1$, $S_2$, and $S_3$ occupy the
$AC$, $AB$, and $BC$ bonds, respectively. The arrows give the current
directions; the sign alternates with $m$, $n$, or $m+n$ as indicated.
(d) Their superposition $j_b\propto(-S_1+S_2+S_3)_b$ gives the CFP
current pattern of Fig.~1(a) in the main text. Colors identify the
three modes, black dots mark kagome sites, and pale lines show the
remaining nearest-neighbor bonds.}
\label{fig:cfp_modes_supp}
\end{figure}

The corresponding chiral PDW amplitudes are
\begin{equation}
\Delta_\alpha
=m_{\rm P}\bigl[
(R_0)_{1\alpha}+i(R_0)_{2\alpha}
\bigr],
\end{equation}
where $R_0$ specifies the orthogonal reference frame.
The bond-resolved pairing amplitudes are obtained
from the projection
\begin{equation}
p_b=(S\bm\Delta)_b.
\end{equation}
For the chosen frame, the three combinations
$(-\Delta_1,\Delta_2,\Delta_3)$ have equal
magnitudes and relative phases separated by
$2\pi/3$. This phase structure characterizes
the chiral PDW configuration.

To specify the phase convention used in the figure,
we introduce
\begin{equation}
\bar\Delta_\alpha=c_\alpha\Delta_\alpha,
\qquad
\bm c=(-1,1,1).
\end{equation}
The three reference phases $\bar\Delta_\alpha$
are distinguished by the ellipse colors.
Each directed bond $b$ has a unique active mode
$\alpha$, with sign
\begin{equation}
\epsilon_b=c_\alpha S_{b\alpha}=\pm1.
\end{equation}
Its pairing amplitude is therefore
$p_b=\epsilon_b\bar\Delta_\alpha$.
A negative sign represents an additional relative
phase shift of $\pi$, rather than a negative
real-valued pairing order parameter.

Under either primitive translation, two of the
three mode amplitudes change sign.
No common charge U(1) rotation can compensate
this transformation, establishing the $2\times2$
translation-symmetry breaking of the PDW.
Reversing the relative-phase cycle produces
the opposite PDW chirality.

The pairing ellipses represent bond-resolved
relative phases.
Their overlap with the current arrows indicates
that the two orders occupy the same bonds.
The configuration in Fig.~1(a) illustrates an
allowed full-rank state. Its energetic stability
is established separately by the Ginzburg--Landau
analysis in Sec.~III.

\subsection{Complete local invariant classification}

We now classify the local polynomial invariants
of the $3\times3$ order-parameter matrix $M$.
The classification applies to the triple-$M$
bond-mode subspace defined above.

In the chosen mode basis, the projected lattice
symmetries are generated by
\begin{equation}
\begin{aligned}
D_1&=\operatorname{diag}(-1,1,-1),\\
D_2&=\operatorname{diag}(1,-1,-1),\\
D_6&=
\begin{pmatrix}
0&-1&0\\
0&0&-1\\
1&0&0
\end{pmatrix},\\
D_\sigma&=
\begin{pmatrix}
0&0&-1\\
0&-1&0\\
-1&0&0
\end{pmatrix}.
\end{aligned}
\end{equation}
These generators produce a group of 24 proper
signed permutation matrices.
Their action can be verified directly from
the real-space bond patterns.
For a lattice operation represented by the
$24\times24$ bond matrix $C$, the corresponding
mode transformation $D$ satisfies
\begin{equation}
CS=SD,\qquad S^TS=8I_3.
\end{equation}
Thus, the selected mode subspace is closed
under the lattice symmetries.

Physical time reversal acts on the pseudospin
components through
$\operatorname{diag}(-1,1,-1)$.
This transformation has determinant $+1$,
although it reverses the LC component.

We next construct the invariants under the
common left $\SO(3)$ action.
At quadratic order, the invariant tensor is
$\delta_{ab}$, giving the Gram matrix
\begin{equation}
G_{\alpha\beta}
=\sum_a M_{a\alpha}M_{a\beta},
\qquad G=M^TM.
\end{equation}
At cubic order, the antisymmetric tensor
$\epsilon_{abc}$ permits the determinant
$\det M$.
At quartic order, the invariant tensors are
products of two Kronecker deltas.
Consequently, the quartic invariants can be
expressed as products of Gram-matrix elements.

Translation symmetry imposes additional constraints.
The three columns carry distinct nontrivial
characters of the translation group
$\mathbb Z_2^2$.
For a monomial containing $p_\alpha$
factors from column $\alpha$, invariance requires
\begin{equation}
p_1+p_3\equiv0\pmod2,\qquad
p_2+p_3\equiv0\pmod2.
\end{equation}
Equivalently, the three column multiplicities
must have the same parity.

At quadratic order, this condition retains
only the diagonal Gram elements
$G_{\alpha\alpha}$.
Their coefficients are related by the point-group
permutations, leaving the single invariant
\begin{equation}
Q=\Tr G.
\end{equation}
At cubic order, the antisymmetric contraction
requires one factor from each column.
The resulting invariant is $\det M$.

At quartic order, the allowed Gram monomials
are
\begin{equation}
G_{\alpha\alpha}^2,\qquad
G_{\alpha\alpha}G_{\beta\beta},\qquad
G_{\alpha\beta}^2.
\end{equation}
Point-group symmetry relates the coefficients
within each family.
Three independent quartic invariants remain:
\begin{equation}
Q^2,\qquad
\Tr G^2,\qquad
\sum_\alpha G_{\alpha\alpha}^2.
\end{equation}
Their independence follows from their distinct
dependence on the entries of positive-definite
Gram matrices.

The cubic invariant is also allowed by the
remaining symmetries.
Every projected lattice matrix $D$ has
$\det D=+1$, and time reversal acts as
a proper transformation in pseudospin space.
Consequently, $\det M$ is invariant under
both operations.

The quartic term
$\sum_\alpha G_{\alpha\alpha}^2$,
with coefficient $w$ in the main text,
preserves the exact pseudospin SU(2) symmetry.
For $w=0$, the SU(2)-symmetric local potential
has an additional accidental right $\SO(3)$
invariance.
The $\gamma_4$ term explicitly breaks the
SO(3) symmetry while preserving
charge U(1).

We independently verify the completeness of this
classification through exact polynomial enumeration.
Starting from all monomials in the nine real entries
of $M$, we first impose the discrete lattice and
time-reversal symmetries. This yields invariant
subspaces of dimensions $0$, $4$, $1$, and $22$
at polynomial degrees one through four, respectively.
We then impose the three infinitesimal generators
of the left $\SO(3)$ action.
The resulting invariant-space dimensions are
$0$, $1$, $1$, and $3$, in agreement with the
five independent invariants derived analytically.

\section{Full-rank Landau minima and phase boundaries}

We first determine the uniform minima of the
SO(3)-symmetric Ginzburg--Landau free energy
and establish the conditions for full-rank order.
We then examine the response to weak symmetry breaking
and derive the anisotropy-dependent phase boundaries
shown in Fig.~2 of the main text.

We introduce
$d_\alpha=G_{\alpha\alpha}\geq0$ and
$b_{\alpha\beta}=G_{\alpha\beta}$.
The quartic SO(3)-symmetric contribution can be
written as
\begin{equation}
f_4=uQ^2+(v+w)\sum_\alpha d_\alpha^2
+2v\sum_{\alpha<\beta}b_{\alpha\beta}^2.
\end{equation}
Since $G=M^TM$ is positive semidefinite,
\begin{equation}
\sum_\alpha d_\alpha^2\geq\frac{Q^2}{3},
\qquad
\Tr G^2\geq\frac{Q^2}{3},
\qquad
\det G\leq\left(\frac Q3\right)^3.
\end{equation}
The equalities are simultaneously attained at
$G=(Q/3)I$.
Consequently, under the sufficient conditions
\begin{equation}
\label{eq:sufficientfive}
|\lambda|>0,\qquad
v\geq0,\qquad
v+w\geq0,\qquad
c\equiv3u+v+w>0,
\end{equation}
the free energy satisfies
\begin{equation}
F_{\rm loc}\geq
rQ-|\lambda|\left(\frac Q3\right)^{3/2}
+\frac c3 Q^2.
\end{equation}
This bound is saturated by the equal-amplitude
orthogonal configuration
\begin{equation}
M=mO,\qquad
O\in\mathrm O(3),\qquad
\det O=-\operatorname{sgn}\lambda.
\end{equation}
The cubic determinant coupling selects the full-rank
configuration at finite amplitude, including the
quartically degenerate limits of
Eq.~\eqref{eq:sufficientfive}.
The sufficient parameter region also includes
$-v\leq w<0$ and permits either sign of $u$,
subject to $c>0$.

For $M=mO$, the free energy reduces to
\begin{equation}
F_0(m)=3rm^2-|\lambda|m^3+3cm^4.
\end{equation}
The nonzero stationary amplitudes satisfy
\begin{equation}
2r-|\lambda|m+4cm^2=0.
\end{equation}
The stable ordered solution is
\begin{equation}
m_+=
\frac{|\lambda|+\sqrt{|\lambda|^2-32cr}}{8c}.
\end{equation}
Comparing its free energy with the disordered
state gives the first-order coexistence boundary
\begin{equation}
r_c(0)=\frac{|\lambda|^2}{36c},
\qquad
m_c=\frac{|\lambda|}{6c}.
\end{equation}
At $r=r_c(0)$, the disordered state $M=0$
and the full-rank configuration $M=m_cO$
are degenerate global minima.
For $r<r_c(0)$, the full-rank state is the
global minimum.
The ordered stationary branch extends to
$r=|\lambda|^2/(32c)$, defining its
metastability limit.
The amplitude curvature at coexistence is
\begin{equation}
H_A=\frac{|\lambda|^2}{18c}>0.
\end{equation}

\subsection{Nine-component Hessian and massive-mode response}

To characterize fluctuations around the full-rank
minimum, we expand
\begin{equation}
M=O(mI+X),
\end{equation}
where $\det O=-\operatorname{sgn}\lambda$.
The fluctuation matrix is decomposed as
\begin{equation}
X=\frac{x_A}{\sqrt3}I+E+T+A,
\end{equation}
where $E$ is diagonal and traceless,
$T$ is symmetric and off-diagonal, and
$A$ is antisymmetric.
The scalar $x_A$ describes the overall
amplitude fluctuation.
All matrix norms below are Frobenius norms.

Expanding the invariants through second order
in $X$ gives
\begin{align}
Q={}&3m^2+2m\Tr X+\Tr(X^TX),\\
\det(mI+X)={}&m^3+m^2\Tr X
+\frac m2\bigl[(\Tr X)^2-\Tr(X^2)\bigr],\\
Q^2={}&9m^4+12m^3\Tr X
+6m^2\Tr(X^TX)+4m^2(\Tr X)^2,\\
\Tr G^2={}&3m^4+4m^3\Tr X
+2m^2\Tr(X^TX)
\nonumber\\
&+m^2\Tr[(X+X^T)^2],\\
\sum_\alpha G_{\alpha\alpha}^2
={}&3m^4+4m^3\Tr X
+2m^2\Tr(X^TX)
\nonumber\\
&+4m^2\sum_\alpha X_{\alpha\alpha}^2.
\end{align}
Substituting these expressions into
$F_{\rm loc}$ at $\gamma_4=0$ and using
$2r=|\lambda|m-4cm^2$, we obtain
\begin{equation}
\delta^2F=
\frac12H_Ax_A^2
+\frac12H_E\|E\|^2
+\frac12H_{T_2}\|T\|^2,
\end{equation}
where
\begin{align}
H_A&=m(8cm-|\lambda|),\\
H_E&=2|\lambda|m+8(v+w)m^2,\\
H_{T_2}&=2|\lambda|m+8vm^2.
\end{align}
The nine real fluctuations therefore separate into
one amplitude mode, two diagonal shear modes,
three off-diagonal shear modes, and three
collective rotation modes:
\begin{equation}
9=1+2+3+3.
\end{equation}
The three collective rotations are exact
zero modes of the SO(3)-symmetric potential.
The lattice-dependent quartic invariant splits
the two shear sectors by
\begin{equation}
H_E-H_{T_2}=8wm^2.
\end{equation}
Positive values of
$H_A$, $H_E$, and $H_{T_2}$ establish
local stability of the full-rank minimum.

We next calculate the deformation induced by
the weak SO(3)-breaking anisotropy
$\gamma_4\sum_\alpha L_\alpha^4$.
At the isotropic configuration $M=mO$, define
\begin{equation}
\hat{\bm n}_{\rm LC}=O^T\hat{\bm z}.
\end{equation}
The anisotropy generates a source for the
symmetric fluctuations $X$,
\begin{equation}
J_{\alpha\beta}
=2\gamma_4m^3
\left(
n_{{\rm LC},\alpha}n_{{\rm LC},\beta}^3
+n_{{\rm LC},\beta}n_{{\rm LC},\alpha}^3
\right).
\end{equation}
Introducing
\begin{equation}
S_4=\sum_\alpha n_{{\rm LC},\alpha}^4,
\end{equation}
the squared projections onto the amplitude
and two shear sectors are
\begin{align}
\|J_A\|^2
={}&\frac{16\gamma_4^2m^6}{3}S_4^2,\\
\|J_E\|^2
={}&16\gamma_4^2m^6
\left(
\sum_\alpha n_{{\rm LC},\alpha}^8
-\frac{S_4^2}{3}
\right),\\
\|J_{T_2}\|^2
={}&8\gamma_4^2m^6
\sum_{\alpha<\beta}
n_{{\rm LC},\alpha}^2
n_{{\rm LC},\beta}^2
\nonumber\\
&\times
\left(
n_{{\rm LC},\alpha}^2
+n_{{\rm LC},\beta}^2
\right)^2.
\end{align}
Minimizing the quadratic free energy gives
the linear response
\begin{equation}
X_\nu=-\frac{J_\nu}{H_\nu},
\qquad
\nu=A,E,T_2.
\end{equation}

At the anisotropy-selected cube-diagonal
orientations,
\begin{equation}
\hat{\bm n}_{\rm LC}
=\frac{(s_1,s_2,s_3)}{\sqrt3},
\qquad s_\alpha=\pm1,
\end{equation}
the diagonal shear source vanishes,
$J_E=0$.
The leading deformation is therefore
determined by the amplitude and
off-diagonal shear responses:
\begin{align}
m_{\rm P}-m
={}&-\frac{4\gamma_4m^3}{9}
\left(
H_A^{-1}-H_{T_2}^{-1}
\right)
+O(\gamma_4^2),\\
m_{\rm L}-m
={}&-\frac{4\gamma_4m^3}{9}
\left(
H_A^{-1}+2H_{T_2}^{-1}
\right)
+O(\gamma_4^2),\\
\frac{m_{\rm L}}{m_{\rm P}}
={}&1-\frac{4\gamma_4m^2}{3H_{T_2}}
+O(\gamma_4^2).
\end{align}
These expressions quantify the anisotropy-induced
splitting between the PDW and LC amplitudes
shown in Fig.~2(b).

Integrating out the massive amplitude and
shear fluctuations yields the directional
potential through second order:
\begin{equation}
\label{eq:relaxedangular}
V_{\rm eff}(\hat{\bm n}_{\rm LC})
=\gamma_4m^4S_4
-\frac12
\left(
\frac{\|J_A\|^2}{H_A}
+\frac{\|J_E\|^2}{H_E}
+\frac{\|J_{T_2}\|^2}{H_{T_2}}
\right)
+O(\gamma_4^3).
\end{equation}
Here $\hat{\bm n}_{\rm LC}$ parametrizes the
orthogonal reference frame.
The relaxed physical LC orientation differs
from this reference direction at order
$\gamma_4$ for general orientations.
At the cube-diagonal minima, the two
directions coincide by symmetry.

The second-order directional potential
contains cubic harmonics up to degree eight,
reflecting the combined response of the
massive modes.
The perturbative expansion applies for
\begin{equation}
\gamma_4m^2\ll
\min\{H_A,H_E,H_{T_2}\},
\qquad
\|X_\nu\|\ll m.
\end{equation}
Within this regime, Weyl's inequality gives
\begin{equation}
\sigma_{\min}(M)
\geq m-\|\delta M\|_2>0.
\end{equation}
Thus, a finite neighborhood of the 
SO(3)-symmetric full-rank minimum remains
full rank under weak anisotropy.

\subsection{Rigid and relaxed directional theories}

We now examine the anisotropy-selected
configurations at finite $\gamma_4$.
For the fixed-shape full-rank parametrization
\begin{equation}
M=\operatorname{diag}
(m_{\rm P},m_{\rm P},m_{\rm L})R,
\end{equation}
the diagonal Gram-matrix elements are
\begin{equation}
G_{\alpha\alpha}
=m_{\rm P}^2+
(m_{\rm L}^2-m_{\rm P}^2)
n_{{\rm LC},\alpha}^2.
\end{equation}
It follows that
\begin{equation}
\sum_\alpha G_{\alpha\alpha}^2
=
\frac{(2m_{\rm P}^2+m_{\rm L}^2)^2}{3}
+(m_{\rm P}^2-m_{\rm L}^2)^2
\left(S_4-\frac13\right).
\end{equation}
The orientation-dependent part of the
fixed-shape free energy is therefore
\begin{equation}
V_{\rm ani}
=\Gamma\left(S_4-\frac13\right),
\end{equation}
with
\begin{equation}
\Gamma=
\gamma_4m_{\rm L}^4
+w(m_{\rm P}^2-m_{\rm L}^2)^2.
\end{equation}
For $\Gamma>0$, the eight cube-diagonal
orientations minimize the potential.
These orientations correspond to the
symmetry-related CFP states discussed
in the main text.
For $\Gamma<0$, the minima lie along
the six coordinate axes.
At $\Gamma=0$, the fixed-shape
orientational potential is degenerate.
The stationary directions with two
nonzero components are saddle points.

We next allow the amplitudes to relax.
For
\begin{equation}
w\geq0,\qquad
v\geq0,\qquad
c>0,\qquad
\gamma_4\geq0,\qquad
|\lambda|>0,
\end{equation}
the minimization over the full matrix
can be reduced to the two amplitudes
$m_{\rm P}$ and $m_{\rm L}$.

To establish this reduction, let
$\sigma_{\min}$ denote the smallest
singular value of $M$.
At fixed singular values,
\begin{equation}
\sum_\alpha G_{\alpha\alpha}^2
\geq\frac{Q^2}{3},
\qquad
\sum_\alpha L_\alpha^4
\geq\frac{\sigma_{\min}^4}{3}.
\end{equation}
For a fixed smallest singular value,
the favorable determinant contribution
and the quartic term proportional to $v$
select equal values for the two
remaining singular values.
The two orientation bounds are
simultaneously saturated by an axial
full-rank configuration whose LC direction
lies along a cube diagonal.

The resulting reduced potential is
\begin{align}
V(m_{\rm P},m_{\rm L})
={}&r(2m_{\rm P}^2+m_{\rm L}^2)
-|\lambda|m_{\rm P}^2m_{\rm L}
\nonumber\\
&+u_{\rm red}
(2m_{\rm P}^2+m_{\rm L}^2)^2
\nonumber\\
&+v(2m_{\rm P}^4+m_{\rm L}^4)
+\frac{\gamma_4}{3}m_{\rm L}^4,
\end{align}
where
\begin{equation}
u_{\rm red}=u+\frac w3.
\end{equation}
Within the stated coefficient domain,
this reduction gives the global uniform
minimum of the original matrix potential.

The local locking curvature can also be
evaluated after relaxation of the massive
shape degrees of freedom.
We express the matrix through its
polar decomposition and separate the
six symmetric shape fluctuations from
the two transverse LC rotations.
The corresponding Hessian blocks are
$H_{SS}$, $H_{S\theta}$, and
$H_{\theta\theta}$.
Eliminating the shape fluctuations
gives the relaxed transverse curvature
matrix
\begin{equation}
\mathsf C_\perp^{\rm rel}
=H_{\theta\theta}
-H_{\theta S}H_{SS}^{-1}H_{S\theta}.
\end{equation}
At a cube-diagonal minimum, its two
eigenvalues coincide by symmetry.
We denote their common value by
$c_\perp^{\rm rel}$, giving
\begin{equation}
V_{\rm eff}
=V_{\min}
+\frac{c_\perp^{\rm rel}}{2}
|\bm\vartheta|^2
+O(|\bm\vartheta|^3).
\end{equation}
This curvature incorporates the static
relaxation of amplitude and shear modes
and determines the bare LC locking length.

For $w=0.12$ and $\gamma_4=0.03$,
using the bulk parameters of the
vortex calculations, we obtain
\begin{equation}
c_\perp^{\rm rel}=0.00838308.
\end{equation}
The corresponding fixed-shape curvature is
\begin{equation}
c_\perp^{\rm rigid}
=\frac{8\Gamma}{3}=0.00843258.
\end{equation}
The fixed-shape locking length is
\begin{equation}
L_{\rm lock}^{\rm rigid}
=\sqrt{\frac{3\rho_\perp}{8\Gamma}}
=8.81119a_0.
\end{equation}
The close agreement between the two
curvatures demonstrates the small
shape-relaxation correction for these
parameters. The relaxed curvature
$c_\perp^{\rm rel}$ is used in the
finite-temperature analysis.

We now determine the equilibrium amplitudes
and the first-order coexistence boundary.
At a stationary point with
$m_{\rm P},m_{\rm L}>0$, define
\begin{equation}
Q=2m_{\rm P}^2+m_{\rm L}^2.
\end{equation}
The reduced Hessian has the elements
\begin{align}
V_{{\rm P}{\rm P}}
={}&16(2u_{\rm red}+v)m_{\rm P}^2,\\
V_{{\rm P}{\rm L}}
={}&2m_{\rm P}
(8u_{\rm red}m_{\rm L}-|\lambda|),\\
V_{{\rm L}{\rm L}}
={}&\frac{|\lambda|m_{\rm P}^2}{m_{\rm L}}
+8\left(
u_{\rm red}+v+\frac{\gamma_4}{3}
\right)m_{\rm L}^2.
\end{align}
The stationarity conditions are
\begin{align}
2r-|\lambda|m_{\rm L}
+4u_{\rm red}Q
+4vm_{\rm P}^2&=0,\\
2rm_{\rm L}-|\lambda|m_{\rm P}^2
+4u_{\rm red}Qm_{\rm L}
+4\left(v+\frac{\gamma_4}{3}\right)
m_{\rm L}^3&=0.
\end{align}
Combining these equations gives
\begin{equation}
(m_{\rm P}^2-m_{\rm L}^2)
(|\lambda|+4vm_{\rm L})
=\frac{4\gamma_4}{3}m_{\rm L}^3.
\end{equation}
Thus, for $\gamma_4>0$ and $v\geq0$,
the equilibrium amplitudes satisfy
$m_{\rm P}\geq m_{\rm L}>0$.
The determinant coupling maintains
a finite LC amplitude throughout
the ordered global-minimum branch.
Indeed, the derivative of the reduced
potential at $m_{\rm L}=0$ is
\begin{equation}
\left.
\frac{\partial V}{\partial m_{\rm L}}
\right|_{m_{\rm L}=0}
=-|\lambda|m_{\rm P}^2<0
\end{equation}
for $m_{\rm P}>0$.
The ordered global minimum therefore
retains full rank.

To obtain the coexistence boundary,
we introduce the amplitude ratio
\begin{equation}
z=\frac{m_{\rm L}}{m_{\rm P}},
\qquad 0<z\leq1,
\end{equation}
and define
\begin{align}
A(z)&=2+z^2,\\
B(z)&=u_{\rm red}A(z)^2
+v(2+z^4)+\frac{\gamma_4}{3}z^4.
\end{align}
The reduced free energy becomes
\begin{equation}
V=
rA(z)m_{\rm P}^2
-|\lambda|z\,m_{\rm P}^3
+B(z)m_{\rm P}^4.
\end{equation}
At coexistence with the disordered
state, the finite-amplitude minimum
satisfies
\begin{equation}
m_{{\rm P},{\rm jump}}
=\frac{|\lambda|z}{2B(z)},
\end{equation}
and
\begin{equation}
r_c(z)
=\frac{|\lambda|^2z^2}
{4A(z)B(z)}.
\end{equation}
Maximizing $r_c(z)$ over
$0<z\leq1$ determines the
first-order boundary shown in
Fig.~2(a) of the main text.

For an interior maximizer,
the stationarity condition is
\begin{equation}
\label{eq:boundarypoly}
u_{\rm red}(2+z^2)^2(1-z^2)
+2v
-\left(v+\frac{\gamma_4}{3}\right)
z^4(1+z^2)=0.
\end{equation}
Equivalently, the coexistence boundary
can be parameterized by
\begin{equation}
\gamma_4(z)=
3\left[
\frac{
u_{\rm red}(2+z^2)^2(1-z^2)+2v
}{
z^4(1+z^2)
}
-v
\right]
\end{equation}
and
\begin{equation}
r_c(z)=
\frac{|\lambda|^2z^2}
{4A(z)B(z)}.
\end{equation}
The global coexistence boundary is
obtained from the maximizing
positive solution.

The envelope theorem gives
\begin{equation}
\frac{dr_c}{d\gamma_4}
=
-\frac{
|\lambda|^2z_c^6
}{
12A(z_c)B(z_c)^2
}<0,
\end{equation}
where $z_c$ is the equilibrium
amplitude ratio at coexistence.
Thus, increasing the SO(3)-breaking
anisotropy shifts the first-order
boundary toward lower $r$.

At the exact SU(2) symmetry point,
$z_c=1$.
For weak anisotropy, the boundary
has the expansion
\begin{equation}
r_c(\gamma_4)
=r_c(0)
-\frac{\gamma_4m_{\rm jump}^2}{9}
+O(\gamma_4^2),
\end{equation}
with
\begin{equation}
m_{\rm jump}=\frac{|\lambda|}{6c}.
\end{equation}

These results establish the robustness of full-rank
order against explicit SO(3) symmetry
breaking. Within the specified coefficient regime,
the anisotropy deforms the equal-amplitude orthogonal
configuration while preserving
$|\det M_*|=m_{\rm P}^2m_{\rm L}>0$
throughout the ordered phase.
The determinant coupling stabilizes the coexistence
of LC and chiral PDW components, while the anisotropy
selects the discrete CFP orientations.

\section{Effective frame free energy and geometric connection}

We derive the effective frame free energy governing
the low-energy fluctuations of the full-rank state.
Starting from the Ginzburg--Landau theory,
we incorporate spatial variations through a
covariant gradient term.
The positive amplitude and shear curvatures
established in Sec.~III allow these massive
fluctuations to be integrated out at long
wavelengths.

The continuum free energy is
\begin{equation}
\label{eq:supp_continuum}
\mathcal F[M]
=\int d^2x\left[
V_{\rm loc}(M)
+\frac K2\sum_i
\Tr[(D_iM)^TD_iM]
\right],
\end{equation}
where $K>0$ is the gradient coefficient and
\begin{equation}
D_iM=\partial_iM-A_{{\rm em},i}J_zM,
\qquad
J_z=
\begin{pmatrix}
0&-1&0\\
1&0&0\\
0&0&0
\end{pmatrix}.
\end{equation}
Here
$\bm A_{\rm em}=(2e/\hbar)\bm A_{\rm phys}$
is the electromagnetic connection in
pair-phase units.
The covariant derivative fixes the
electromagnetic charge convention.
This gradient model provides the
continuum description used in the main text.

At length scales exceeding the recovery lengths
of the massive amplitude and shear modes,
the order parameter can be parametrized as
\begin{equation}
M(\bm x)
=\operatorname{diag}
(m_{\rm P},m_{\rm P},m_{\rm L})R(\bm x).
\end{equation}
The amplitudes $m_{\rm P}$ and $m_{\rm L}$
are determined by the uniform minimum,
while the orthogonal matrix $R(\bm x)$
describes the low-energy orientational
degrees of freedom.
The effects of shape relaxation are
incorporated through the effective
directional potential derived in Sec.~III
and higher-gradient corrections.

We denote the three orthonormal rows
of $R$ by
$(\bm t_1,\bm t_2,\hat{\bm n}_{\rm LC})$.
Their spatial variations are described
by three scalar frame derivatives:
\begin{equation}
\begin{aligned}
\omega_i
&=\bm t_1\cdot\partial_i\bm t_2,\\
\alpha_i
&=\hat{\bm n}_{\rm LC}\cdot\partial_i\bm t_1
=-\bm t_1\cdot\partial_i\hat{\bm n}_{\rm LC},\\
\beta_i
&=\hat{\bm n}_{\rm LC}\cdot\partial_i\bm t_2
=-\bm t_2\cdot\partial_i\hat{\bm n}_{\rm LC}.
\end{aligned}
\end{equation}
The orthonormality conditions give
\begin{align}
\partial_i\bm t_1
&=-\omega_i\bm t_2
+\alpha_i\hat{\bm n}_{\rm LC},\\
\partial_i\bm t_2
&=\omega_i\bm t_1
+\beta_i\hat{\bm n}_{\rm LC},\\
\partial_i\hat{\bm n}_{\rm LC}
&=-\alpha_i\bm t_1-\beta_i\bm t_2.
\end{align}
Consequently,
\begin{equation}
|\partial_i\hat{\bm n}_{\rm LC}|^2
=\alpha_i^2+\beta_i^2
\end{equation}
and
\begin{equation}
|\partial_i\bm t_1|^2
+|\partial_i\bm t_2|^2
=
|\partial_i\hat{\bm n}_{\rm LC}|^2
+2\omega_i^2.
\end{equation}

The generator $J_z$ rotates the two
PDW quadratures while preserving the
LC component.
The three rows of $D_iM$ are therefore
\begin{equation}
\begin{aligned}
&m_{\rm P}
(\partial_i\bm t_1+A_{{\rm em},i}\bm t_2),\\
&m_{\rm P}
(\partial_i\bm t_2-A_{{\rm em},i}\bm t_1),\\
&m_{\rm L}\partial_i\hat{\bm n}_{\rm LC}.
\end{aligned}
\end{equation}
Using the orthogonal decomposition
above, we obtain
\begin{equation}
\label{eq:supp_frame_metric}
\begin{aligned}
\Tr[(D_iM)^TD_iM]
={}&(m_{\rm P}^2+m_{\rm L}^2)
|\partial_i\hat{\bm n}_{\rm LC}|^2\\
&+2m_{\rm P}^2
(\omega_i-A_{{\rm em},i})^2.
\end{aligned}
\end{equation}
The corresponding stiffnesses are
\begin{equation}
\rho_\perp=K(m_{\rm P}^2+m_{\rm L}^2),
\qquad
\rho_s=2Km_{\rm P}^2.
\end{equation}
Here $\rho_\perp$ characterizes
fluctuations of the LC orientation,
while $\rho_s$ governs rotations of
the two PDW quadratures about the
LC direction.

The fixed-shape parametrization also
determines the orientational contribution
to the local potential:
\begin{equation}
\label{eq:supp_frame_potential}
\begin{aligned}
&V_{\rm loc}
\bigl(
\operatorname{diag}
(m_{\rm P},m_{\rm P},m_{\rm L})R
\bigr)\\
&\quad=
V_{\rm bulk}(m_{\rm P},m_{\rm L})
+\Gamma_{\rm ani}
\left(
\sum_{\alpha=1}^3
n_{{\rm LC},\alpha}^4-\frac13
\right),
\end{aligned}
\end{equation}
where $V_{\rm bulk}$ is independent
of the frame orientation and
\begin{equation}
\Gamma_{\rm ani}
=\gamma_4m_{\rm L}^4
+w(m_{\rm P}^2-m_{\rm L}^2)^2.
\end{equation}
The coefficient $w$ preserves the
pseudospin SU(2) symmetry.
Once the explicit anisotropy produces
$m_{\rm P}\neq m_{\rm L}$, this term
also contributes to the LC-orientation
potential.
At the exact SU(2) point,
$m_{\rm P}=m_{\rm L}=m$ and
$\gamma_4=0$, yielding
$\Gamma_{\rm ani}=0$.

For $\Gamma_{\rm ani}>0$,
the Cauchy--Schwarz inequality gives
\begin{equation}
\sum_{\alpha=1}^3n_{{\rm LC},\alpha}^4
\geq
\frac13
\left(
\sum_{\alpha=1}^3
n_{{\rm LC},\alpha}^2
\right)^2
=\frac13.
\end{equation}
Equality requires
$n_{{\rm LC},\alpha}^2=1/3$
for all three components.
The eight minima are therefore
\begin{equation}
\hat{\bm n}_{{\rm LC},\bm s}
=\frac{(s_1,s_2,s_3)}{\sqrt3},
\qquad s_\alpha=\pm1.
\end{equation}
These orientations correspond to
the eight symmetry-related CFP
configurations illustrated in
Fig.~\ref{fig:domains_supp}(a).
Primitive translations reverse
pairs of components, while time
reversal reverses all three.

Within each LC domain, the
two PDW quadratures retain a
continuous rotational degree of
freedom in the plane perpendicular
to $\hat{\bm n}_{\rm LC}$.
We now express this degree of
freedom through a local reference
basis and derive its geometric
connection to the LC texture.

\subsection{Geometric connection and local frame conventions}

We first consider the positive-determinant
sector, $\chi_{\det}=+1$.
The orthonormal PDW quadratures satisfy
\begin{equation}
\bm t_1\times\bm t_2
=\hat{\bm n}_{\rm LC}.
\end{equation}
We introduce a local orthonormal
reference basis $(\bm e_1,\bm e_2)$
perpendicular to $\hat{\bm n}_{\rm LC}$,
with
$\bm e_1\times\bm e_2
=\hat{\bm n}_{\rm LC}$.
The physical PDW quadratures are
parametrized as
\begin{equation}
\label{eq:tangent_phase_convention}
\begin{aligned}
\bm t_1
&=\cos\phi_{\rm P}\,\bm e_1
-\sin\phi_{\rm P}\,\bm e_2,\\
\bm t_2
&=\sin\phi_{\rm P}\,\bm e_1
+\cos\phi_{\rm P}\,\bm e_2.
\end{aligned}
\end{equation}
Equivalently,
\begin{equation}
\bm t_1+i\bm t_2
=e^{i\phi_{\rm P}}
(\bm e_1+i\bm e_2).
\end{equation}
The complex PDW amplitudes are thus
\begin{equation}
\Delta_\alpha
=m_{\rm P}e^{i\phi_{\rm P}}
(e_{1\alpha}+ie_{2\alpha}).
\end{equation}
The angle $\phi_{\rm P}$ represents
the common PDW phase relative to
the local reference basis.

Differentiating
Eq.~\eqref{eq:tangent_phase_convention}
gives
\begin{equation}
\label{eq:connection_definition}
\omega_i
=\bm t_1\cdot\partial_i\bm t_2
=\partial_i\phi_{\rm P}
+A_{{\rm geo},i},
\end{equation}
where
\begin{equation}
A_{{\rm geo},i}
=\bm e_1\cdot\partial_i\bm e_2
\end{equation}
defines the geometric connection.
It describes the rotation of the
local transverse reference basis
induced by spatial variations of
the LC orientation.

Consider a local rotation of the
reference basis by an arbitrary
angle $\chi(\bm x)$:
\begin{equation}
\begin{aligned}
\bm e_1'
&=\cos\chi\,\bm e_1
-\sin\chi\,\bm e_2,\\
\bm e_2'
&=\sin\chi\,\bm e_1
+\cos\chi\,\bm e_2.
\end{aligned}
\end{equation}
The geometric connection and
the PDW phase transform as
\begin{equation}
\begin{aligned}
A_{{\rm geo},i}'
&=A_{{\rm geo},i}+\partial_i\chi,\\
\phi_{\rm P}'
&=\phi_{\rm P}-\chi.
\end{aligned}
\end{equation}
Their combination therefore satisfies
\begin{equation}
\partial_i\phi_{\rm P}'
+A_{{\rm geo},i}'
=
\partial_i\phi_{\rm P}
+A_{{\rm geo},i}.
\end{equation}
This establishes invariance under
local rotations of the reference basis.

The electromagnetic charge transformation
acts separately as
\begin{equation}
\phi_{\rm P}\mapsto\phi_{\rm P}+\zeta,
\qquad
A_{{\rm em},i}\mapsto
A_{{\rm em},i}+\partial_i\zeta.
\end{equation}
The complete covariant phase gradient is
therefore
\begin{equation}
\partial_i\phi_{\rm P}
+A_{{\rm geo},i}
-A_{{\rm em},i}.
\end{equation}
Combining this result with
Eqs.~\eqref{eq:supp_frame_metric}
and \eqref{eq:supp_frame_potential}
yields the effective frame free energy
\begin{equation}
\begin{aligned}
\mathcal F_{\rm frame}
=\int d^2x\Bigg[
&\frac{\rho_\perp}{2}
|\nabla\hat{\bm n}_{\rm LC}|^2+\frac{\rho_s}{2}
\left(
\nabla\phi_{\rm P}
+\bm A_{\rm geo}
-\bm A_{\rm em}
\right)^2+\Gamma_{\rm ani}
\left(
\sum_{\alpha=1}^3
n_{{\rm LC},\alpha}^4-\frac13
\right)
\Bigg],
\end{aligned}
\end{equation}
up to an orientation-independent
bulk contribution.

We next derive explicit expressions
for the geometric connection.
Parametrize the LC orientation by
spherical coordinates:
\begin{equation}
\hat{\bm n}_{\rm LC}
=
(\sin\theta\cos\psi,
\sin\theta\sin\psi,
\cos\theta).
\end{equation}
A local orthonormal tangent basis is
\begin{align}
\bm e_\theta
&=(\cos\theta\cos\psi,
\cos\theta\sin\psi,
-\sin\theta),\\
\bm e_\psi
&=(-\sin\psi,\cos\psi,0).
\end{align}
It satisfies
$\bm e_\theta\times\bm e_\psi
=\hat{\bm n}_{\rm LC}$.
The corresponding connection is
\begin{equation}
A_{\rm geo}^{\rm pol}
=\bm e_\theta\cdot d\bm e_\psi
=-\cos\theta\,d\psi.
\end{equation}

Local rotations of this basis
provide regular representations
near the north and south poles.
Choosing $\chi=\psi$ in the
northern chart and $\chi=-\psi$
in the southern chart gives
\begin{equation}
\label{eq:connection_patches}
\begin{aligned}
A_{\rm geo}^{N}
&=(1-\cos\theta)\,d\psi,\\
A_{\rm geo}^{S}
&=-(1+\cos\theta)\,d\psi.
\end{aligned}
\end{equation}
On their common domain,
\begin{equation}
A_{\rm geo}^{N}
-A_{\rm geo}^{S}=2\,d\psi.
\end{equation}
The northern connection can also
be expressed directly in terms
of the LC orientation:
\begin{equation}
A_{{\rm geo},i}^{N}
=
\frac{
n_{{\rm LC},1}\partial_i n_{{\rm LC},2}
-n_{{\rm LC},2}\partial_i n_{{\rm LC},1}
}{
1+n_{{\rm LC},3}
},
\qquad n_{{\rm LC},3}\neq-1.
\end{equation}
The PDW phases in the two charts
are related by
\begin{equation}
\phi_{{\rm P},N}
=\phi_{{\rm P},S}-2\psi
\pmod{2\pi}.
\end{equation}
These transition functions describe
the local reference frames of the
oriented tangent bundle over $S^2$.

The geometric connection has the
curvature
\begin{equation}
\label{eq:connection_curvature}
\begin{aligned}
&\partial_xA_{{\rm geo},y}
-\partial_yA_{{\rm geo},x}\\
&\quad=
\hat{\bm n}_{\rm LC}\cdot
\left(
\partial_x\hat{\bm n}_{\rm LC}
\times
\partial_y\hat{\bm n}_{\rm LC}
\right).
\end{aligned}
\end{equation}
In spherical coordinates,
\begin{equation}
dA_{\rm geo}
=\sin\theta\,d\theta\wedge d\psi.
\end{equation}
The curvature flux over the
oriented sphere is
\begin{equation}
\int_{S^2}dA_{\rm geo}=4\pi.
\end{equation}
The corresponding Euler number is
\begin{equation}
\frac{1}{2\pi}
\int_{S^2}dA_{\rm geo}=2.
\end{equation}
This geometric property determines
the factor of two in the relation
between PDW vorticity and
chirality skyrmion charge.

The geometric connection also
determines the phase accumulated
under parallel transport.
For a locally parallel-transported
PDW frame,
\begin{equation}
\nabla\phi_{\rm P}
+\bm A_{\rm geo}=0.
\end{equation}
Along a closed contour enclosing
an oriented solid angle $\Omega$,
the phase change satisfies
\begin{equation}
\Delta\phi_{\rm P}
=-\Omega\pmod{2\pi}.
\end{equation}

For later use, consider small
transverse fluctuations about a
fixed LC orientation.
In a regular local chart, the
geometric connection expands as
\begin{equation}
\begin{aligned}
A_{{\rm geo},i}
={}&\frac12
\left(
\vartheta_1\partial_i\vartheta_2
-\vartheta_2\partial_i\vartheta_1
\right)\\
&+O(\vartheta^3\partial_i\vartheta).
\end{aligned}
\end{equation}
This expression enters the
Gaussian matching calculation
in Sec.~VI.

We finally extend the construction
to the determinant sector
$\chi_{\det}=-1$.
The physical LC orientation remains
$\hat{\bm n}_{\rm LC}$, while the
PDW chirality satisfies
\begin{equation}
\bm t_1\times\bm t_2
=\chi_{\det}\hat{\bm n}_{\rm LC}.
\end{equation}
An oriented reference basis is
$(\bm e_\theta,\chi_{\det}\bm e_\psi)$.
The corresponding local connections are
\begin{equation}
\begin{aligned}
A_{\rm geo}^{N}
&=\chi_{\det}
(1-\cos\theta)\,d\psi,\\
A_{\rm geo}^{S}
&=-\chi_{\det}
(1+\cos\theta)\,d\psi,
\end{aligned}
\end{equation}
with phase transition function
\begin{equation}
\phi_{{\rm P},N}
-\phi_{{\rm P},S}
=-2\chi_{\det}\psi
\pmod{2\pi}.
\end{equation}
The curvature becomes
\begin{equation}
\begin{aligned}
&\partial_xA_{{\rm geo},y}
-\partial_yA_{{\rm geo},x}\\
&\quad=
\chi_{\det}\,
\hat{\bm n}_{\rm LC}\cdot
\left(
\partial_x\hat{\bm n}_{\rm LC}
\times
\partial_y\hat{\bm n}_{\rm LC}
\right).
\end{aligned}
\end{equation}
Its flux over the sphere is
$4\pi\chi_{\det}$.
For a full-rank texture with
fixed far-field orientation,
the integrated curvature gives
\begin{equation}
2\pi n
=4\pi\chi_{\det}\mathcal Q_{\rm LC},
\end{equation}
or equivalently,
\begin{equation}
\mathcal Q_{\rm LC}
=\chi_{\det}\frac n2.
\end{equation}
This establishes the geometric
origin of the vortex–skyrmion
correspondence derived in
Sec.~VII.
The transformation laws under
local reference-basis rotations
and charge U(1) remain identical
in both determinant sectors.

\subsection{LC locking and transverse-mode matching}

We now expand the frame theory
around an anisotropy-selected CFP
orientation.
Let
\begin{equation}
\hat{\bm n}_{{\rm LC},0}
=\frac{\bm s}{\sqrt3},
\qquad
\bm s=(s_1,s_2,s_3),
\qquad s_\alpha=\pm1.
\end{equation}
Choose orthonormal transverse
vectors $(\bm e_1,\bm e_2)$
at this minimum.
Small LC-orientation fluctuations
are parametrized by
\begin{equation}
\begin{aligned}
\hat{\bm n}_{\rm LC}
={}&
\sqrt{1-|\bm\vartheta|^2}\,
\hat{\bm n}_{{\rm LC},0}\\
&+\vartheta_1\bm e_1
+\vartheta_2\bm e_2,
\end{aligned}
\end{equation}
where
$\bm\vartheta=(\vartheta_1,\vartheta_2)$.

Expanding the anisotropy potential
around the selected minimum gives
\begin{equation}
V_{\rm ani}
=\frac{4\Gamma_{\rm ani}}{3}
|\bm\vartheta|^2
+O(|\bm\vartheta|^3).
\end{equation}
The fixed-shape transverse
curvature is therefore
\begin{equation}
c_\perp^{\rm rigid}
=\frac{8\Gamma_{\rm ani}}{3}.
\end{equation}
Combining this curvature with
the orientational stiffness
$\rho_\perp$ defines the
fixed-shape locking length
\begin{equation}
L_{\rm lock}^{\rm rigid}
=
\sqrt{\frac{\rho_\perp}
{c_\perp^{\rm rigid}}}
=
\sqrt{\frac{3\rho_\perp}
{8\Gamma_{\rm ani}}}.
\end{equation}
The corresponding bare locking
length after static amplitude
and shear relaxation is
\begin{equation}
L_{\rm lock}^{(0)}
=
\sqrt{\frac{\rho_\perp}
{c_\perp^{\rm rel}}},
\end{equation}
where $c_\perp^{\rm rel}$
is the relaxed curvature
derived in Sec.~III.

The anisotropy gives the two
transverse LC-orientation modes
a finite restoring force.
The common PDW phase remains
a continuous degree of freedom
protected by charge U(1).

At finite temperature, the
frame stiffness and anisotropy
are renormalized by orientational
fluctuations.
The SO(3) renormalization-group
analysis in Sec.~V determines
the scale $L_{\rm match}$ at which
the LC orientation becomes locked.
Within the controlled locking regime,
the massive transverse fluctuations
can be integrated out to obtain
the effective compact phase theory.

The corresponding Gaussian
correction to the phase stiffness
is evaluated in Sec.~VI.A using
the matched coefficients and
short-distance cutoff.
The resulting phase stiffness
$\rho_s^{\rm match}$ supplies
the initial condition
\begin{equation}
k_{\rm BKT}(0)
=\frac{\rho_s^{\rm match}}{T}
\end{equation}
for the BKT renormalization-group
flow.
The long-distance stiffness is
then
\begin{equation}
\rho_s^{\rm R}
=T\,k_{\rm BKT}(\infty).
\end{equation}
This construction connects the
anisotropy-locked frame theory
to the algebraic PDW correlations
discussed in the main text.

\section{One-loop SO(3) flow and anisotropy crossover}

We derive the one-loop renormalization-group (RG)
equations governing the competition between thermal
orientational fluctuations and anisotropy-induced
locking of the LC direction. The analysis begins
with the isotropic SO(3) frame theory and treats
weak SU(2)-breaking anisotropy perturbatively.
The resulting flow determines the regime of
controlled LC-orientation locking illustrated
in Fig.~\ref{fig:domains_supp}(b).

At the exact SU(2) symmetry point,
$m_{\rm P}=m_{\rm L}=m$, and the frame
stiffnesses satisfy
\begin{equation}
\rho_\perp=\rho_s=\rho_0=2Km^2.
\end{equation}
For an infinitesimal rotation
$R\mapsto e^{\bm\omega\cdot\bm J}R$,
the gradient free energy takes the form
\begin{equation}
\mathcal F_{\rm grad}
=\frac{\rho_0}{2}
\int d^2x\,|\nabla\bm\omega|^2.
\end{equation}
The corresponding SO(3) frame can be represented
locally by an SU(2) lift parametrized by a unit
quaternion $\bm q\in S^3$:
\begin{equation}
\bm q=
\left(
\cos\frac{|\bm\omega|}{2},
\hat{\bm\omega}
\sin\frac{|\bm\omega|}{2}
\right).
\end{equation}
Near the identity,
\begin{equation}
|\nabla\bm q|^2
=\frac14|\nabla\bm\omega|^2
+O(\omega^2|\nabla\omega|^2).
\end{equation}
The isotropic frame theory therefore has
the local form of an O(4) nonlinear
sigma model,
\begin{equation}
\mathcal F_{O(4)}
=\frac{\rho_4}{2}
\int d^2x\,|\nabla\bm q|^2,
\qquad
\rho_4=4\rho_0.
\end{equation}
The identification
$\bm q\sim-\bm q$ reproduces the
global SO(3) configuration space.
The local smooth-fluctuation RG is
determined by the geometry of $S^3$.

We introduce the ultraviolet momentum cutoff
\begin{equation}
\Lambda_0=a_0^{-1},
\end{equation}
where $a_0$ is the short-distance cutoff
of the effective frame theory.
The logarithmic coarse-graining scale is
defined as
\begin{equation}
s_{\rm RG}
=\ln\frac{\Lambda_0}{\Lambda}
=\ln\frac{L_{\rm RG}}{a_0},
\qquad
L_{\rm RG}=a_0e^{s_{\rm RG}}.
\end{equation}
At fixed temperature $T$, the Gaussian
propagator of the small frame rotations
is proportional to
$T/(\rho_0|\bm k|^2)$.
Integration over an infinitesimal
momentum shell gives
\begin{equation}
\int_{\Lambda e^{-ds_{\rm RG}}
<|\bm k|<\Lambda}
\frac{d^2k}{(2\pi)^2|\bm k|^2}
=\frac{ds_{\rm RG}}{2\pi}.
\end{equation}
The logarithmic shell integral
controls the renormalization of
the frame stiffness.
After integrating out the shell,
the coordinate rescaling
$\bm x'=e^{-ds_{\rm RG}}\bm x$
restores the ultraviolet cutoff.

To calculate the one-loop correction,
we separate the quaternion field into
a slowly varying background $\bar{\bm q}$
and three transverse normal-coordinate
fluctuations $\zeta_a$ on $S^3$.
Their Gaussian contraction is
\begin{equation}
\label{eq:O4_fast_contraction}
\begin{aligned}
\langle\zeta_a(\bm x)\zeta_b(\bm x)\rangle_>
&=\delta_{ab}\frac{T}{\rho_4}
\int_>
\frac{d^2k}{(2\pi)^2|\bm k|^2}\\
&=\delta_{ab}
\frac{T\,ds_{\rm RG}}{2\pi\rho_4}.
\end{aligned}
\end{equation}
The quadratic background-field expansion
contains the curvature contribution
\begin{equation}
-\frac{\rho_4}{2T}
\int d^2x\,
\mathcal R_{acbd}(\bar{\bm q})
\zeta_a\zeta_b
\partial_i\bar q_c
\partial_i\bar q_d,
\end{equation}
where $\mathcal R_{acbd}$ denotes
the Riemann curvature tensor
of the unit three-sphere.

Contracting the transverse fluctuations
produces the Ricci tensor
\begin{equation}
\mathcal R_{cd}=2g_{cd}.
\end{equation}
The resulting correction to the
background-field action is
\begin{equation}
-\frac{ds_{\rm RG}}{4\pi}
\int d^2x\,
\mathcal R_{cd}
\partial_i\bar q_c
\partial_i\bar q_d.
\end{equation}
Comparison with the O(4) gradient
action gives
\begin{equation}
\frac{d\rho_4}{ds_{\rm RG}}
=-\frac{T}{\pi}.
\end{equation}
Using $\rho_4=4\rho$, we obtain
the one-loop flow of the isotropic
frame stiffness:
\begin{equation}
\label{eq:rhoRG}
\frac{d\rho}{ds_{\rm RG}}
=-\frac{T}{4\pi}
+O\left(\frac{T^2}{\rho}\right).
\end{equation}
To leading order, with
$\rho(0)=\rho_0$, the solution is
\begin{equation}
\rho(s_{\rm RG})
=\rho_0-\frac{T}{4\pi}s_{\rm RG}.
\end{equation}

The decreasing stiffness reflects
the growth of nonlinear orientational
fluctuations under coarse graining.
The corresponding strong-fluctuation
length is estimated by
\begin{equation}
\xi_{\SO(3)}
\sim a_0
\exp\left(\frac{4\pi\rho_0}{T}\right).
\end{equation}
This length characterizes the
crossover toward strong fluctuations
of the isotropic SO(3) frame at
finite temperature
\cite{Polyakov1975,NelsonPelcovits1977}.
It provides the reference scale
against which anisotropy-induced
LC locking is compared.

We next determine the RG flow of
the SU(2)-breaking anisotropy.
The directional potential derived
in Sec.~IV is
\begin{equation}
V_{\rm ani}
=\Gamma_{\rm ani}
\left(
\sum_{\alpha=1}^3
n_{{\rm LC},\alpha}^4-\frac13
\right).
\end{equation}
Its orientational dependence can
be separated into a cubic harmonic
and a constant:
\begin{equation}
\sum_{\alpha=1}^3n_{{\rm LC},\alpha}^4
-\frac13
=
Y_4(\hat{\bm n}_{\rm LC})
+\frac4{15},
\end{equation}
where
\begin{equation}
Y_4(\hat{\bm n}_{\rm LC})
=
\sum_{\alpha=1}^3
n_{{\rm LC},\alpha}^4-\frac35.
\end{equation}
The constant contributes to the
orientation-independent free energy,
while $Y_4$ governs the locking
of the LC direction.

The harmonic character of $Y_4$
can be established by introducing
the homogeneous polynomial
\begin{equation}
H_4(\bm x)
=\sum_{\alpha=1}^3x_\alpha^4
-\frac35|\bm x|^4.
\end{equation}
In three dimensions,
\begin{equation}
\nabla^2\sum_{\alpha=1}^3x_\alpha^4
=12|\bm x|^2,
\qquad
\nabla^2|\bm x|^4=20|\bm x|^2.
\end{equation}
Consequently,
\begin{equation}
\nabla^2H_4=0.
\end{equation}
Its restriction to the unit sphere
is therefore a spherical harmonic
of degree $j=4$, satisfying
\begin{equation}
\nabla_{S^2}^2Y_4=-20Y_4.
\end{equation}

To evaluate its renormalization,
we integrate out the two transverse
orientational fluctuations of
$\hat{\bm n}_{\rm LC}$.
Their shell covariance is
\begin{equation}
\langle
\delta\vartheta_a\delta\vartheta_b
\rangle_>
=\delta_{ab}
\frac{T\,ds_{\rm RG}}{2\pi\rho}.
\end{equation}
Expanding the anisotropy potential
through second order in these
fluctuations produces
\begin{equation}
\delta Y_4
=
\frac{T\,ds_{\rm RG}}{4\pi\rho}
\nabla_{S^2}^2Y_4.
\end{equation}
The coordinate rescaling contributes
the engineering scaling dimension
two of the anisotropy coefficient.
Combining both contributions gives
\begin{equation}
\label{eq:gammaRG}
\frac{d\ln\Gamma_{\rm ani}}{ds_{\rm RG}}
=
2-\frac{5T}{\pi\rho(s_{\rm RG})}
+O\left(
\frac{T^2}{\rho^2},
\Gamma_{\rm ani}
\right).
\end{equation}
This equation describes the leading
renormalization of the quartic
orientational anisotropy.

More generally, a spherical harmonic
of degree $j$ obeys the linearized
one-loop flow
\begin{equation}
\frac{d\ln\Gamma_j}{ds_{\rm RG}}
=
2-\frac{j(j+1)T}{4\pi\rho}.
\end{equation}
The shape-relaxed directional potential
in Eq.~\eqref{eq:relaxedangular}
also generates higher cubic harmonics
at order $\gamma_4^2/H_\nu$.
The $j=4$ flow provides the leading
weak-anisotropy description.
Its perturbative regime is specified by
\begin{equation}
\frac{T}{\rho}\ll1,
\qquad
\frac{\Gamma_{\rm ani}a_0^2}{\rho}\ll1,
\qquad
\frac{\gamma_4m^2}{H_\nu}\ll1.
\end{equation}
The finite shape-mode response enters
the initial directional curvature,
while the leading RG evolution is
governed by the $j=4$ harmonic.

Combining Eqs.~\eqref{eq:rhoRG}
and \eqref{eq:gammaRG} gives
\begin{equation}
\begin{aligned}
\Gamma_{\rm ani}(s_{\rm RG})
={}&\Gamma_{\rm ani}(0)
e^{2s_{\rm RG}}\\
&\times
\left[
\frac{\rho(s_{\rm RG})}{\rho_0}
\right]^{20}.
\end{aligned}
\end{equation}
This result describes the competition
between the engineering growth of
the anisotropy and its suppression
by thermal orientational fluctuations.

We now use this flow to define
the renormalized LC locking scale.
The initial transverse curvature,
including static amplitude and
shear relaxation, is denoted by
$c_{\perp,0}^{\rm rel}$.
As derived in Sec.~III,
\begin{equation}
c_{\perp,0}^{\rm rel}
=\frac{8\Gamma_{\rm ani}(0)}{3}
+O\left(\frac{\gamma_4^2}{H_\nu}\right).
\end{equation}
The leading anisotropy flow is
applied to this initial curvature.

For convenience, introduce the
dimensionless temperature and
initial locking strength
\begin{equation}
\tau=\frac{T}{\rho_0},
\qquad
h_0=
\frac{c_{\perp,0}^{\rm rel}a_0^2}{\rho_0}.
\end{equation}
The ratio of the running transverse
curvature to the frame stiffness is
\begin{equation}
\label{eq:matchimplicit}
\begin{aligned}
h_{\rm lock}(s_{\rm RG};\tau)
&=
\frac{c_\perp(s_{\rm RG})a_0^2}
{\rho(s_{\rm RG})}\\
&=
h_0e^{2s_{\rm RG}}
\left(
1-\frac{\tau s_{\rm RG}}{4\pi}
\right)^{19}.
\end{aligned}
\end{equation}
The exponent $19$ follows from
the exponent $20$ in the anisotropy
flow and the additional factor
$\rho^{-1}$ in $h_{\rm lock}$.

The onset of transverse locking is
determined by the first solution
of
\begin{equation}
h_{\rm lock}(s_{\rm match};\tau)=1
\end{equation}
along the initial increasing branch
of the flow.
The corresponding matching length is
\begin{equation}
L_{\rm match}
=a_0e^{s_{\rm match}}.
\end{equation}
At zero temperature, the matching
coordinate is
\begin{equation}
X_0=-\frac12\ln h_0.
\end{equation}
For $\tau X_0\ll1$, the finite-temperature
solution has the expansion
\begin{equation}
s_{\rm match}
=
X_0+\frac{19\tau X_0}{8\pi}
+O\left(\tau^2X_0^2\right).
\end{equation}
Thermal orientational fluctuations
therefore increase the length scale
required for anisotropy locking.

The bare locking length used in
Fig.~\ref{fig:domains_supp}(b) is defined using the
physical LC-orientation stiffness:
\begin{equation}
L_{\rm lock}^{(0)}
=
\sqrt{
\frac{\rho_\perp}
{c_{\perp,0}^{\rm rel}}
}.
\end{equation}
Its logarithmic form is
\begin{equation}
X_{\rm lock}
=
\ln\frac{L_{\rm lock}^{(0)}}{a_0}.
\end{equation}
The relation between the two
initial coordinates is
\begin{equation}
h_0=
\frac{\rho_\perp}{\rho_0}
e^{-2X_{\rm lock}}.
\end{equation}
This distinction retains the
finite-anisotropy difference between
$\rho_\perp$ and the isotropic
reference stiffness $\rho_0$.

The frame description applies at
length scales exceeding the
amplitude and shear recovery lengths.
The corresponding scale hierarchy is
\begin{equation}
a_0,\xi_A,\xi_E,\xi_{T_2}
\ll L_{\rm lock}^{(0)}.
\end{equation}
Controlled anisotropy locking further
requires the matching scale to lie
within the weak-fluctuation regime:
\begin{equation}
a_0\ll L_{\rm match}
\ll\xi_{\SO(3)}.
\end{equation}
These conditions define the regime
in which the full frame theory can
be reduced to an anisotropy-locked
LC orientation and a compact PDW
phase degree of freedom.

\begin{figure}[t]
\includegraphics[width=.82\textwidth]{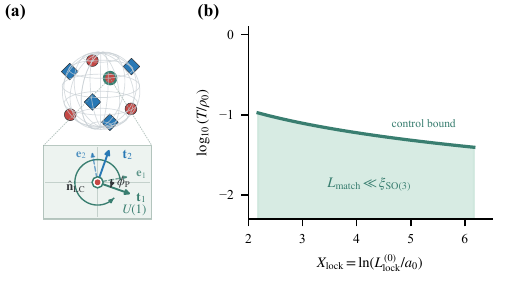}
\caption{Anisotropy locking and finite-temperature matching.
(a) Eight loop-current orientations form discrete CFP domains,
while each domain retains a continuous PDW phase.
(b) Competition between locking and SO(3) fluctuations for
$r=-0.5$, $|\lambda|=0.6$, $u=0.2$, $v=0.3$, $w=0.12$,
and $K=a_0=1$. The shaded region meets the stated perturbative
matching criterion.}
\label{fig:domains_supp}
\end{figure}

\subsection{Controlled anisotropy locking in Fig.~\ref{fig:domains_supp}(b)}

We apply the preceding RG analysis
to the parameters used in Fig.~\ref{fig:domains_supp}(b).
For each anisotropy coefficient in
the range
\begin{equation}
10^{-5}\leq\gamma_4\leq0.03,
\end{equation}
we minimize the homogeneous
Ginzburg--Landau potential with
\begin{equation}
r=-0.5,\qquad
|\lambda|=0.6,\qquad
u=0.2,\qquad
v=0.3,\qquad
w=0.12.
\end{equation}
We set $K=a_0=1$.
The equilibrium amplitudes determine
\begin{equation}
\rho_\perp
=K(m_{\rm P}^2+m_{\rm L}^2),
\end{equation}
and the isotropic reference
stiffness is evaluated as
\begin{equation}
\rho_0=2Km^2
\end{equation}
at the same value of $r$.
The relaxed transverse curvature
$c_{\perp,0}^{\rm rel}$ is obtained
from the Schur complement of the
full Hessian in Sec.~III.

The horizontal axis of Fig.~\ref{fig:domains_supp}(b)
is
\begin{equation}
X_{\rm lock}
=\frac12\ln
\left(
\frac{\rho_\perp}
{c_{\perp,0}^{\rm rel}a_0^2}
\right),
\end{equation}
while the vertical axis represents
$\log_{10}(T/\rho_0)$.
The figure therefore compares the
bare LC locking length with the
normalized thermal fluctuation scale.

To identify a perturbatively controlled
locking regime, we impose the
reference threshold
\begin{equation}
\tau s_{\rm match}=\frac14.
\end{equation}
Substituting
$s_{\rm match}=1/(4\tau)$
into Eq.~\eqref{eq:matchimplicit}
gives
\begin{equation}
\label{eq:fig3_control}
\ln h_0+\frac{1}{2\tau}
+19\ln\left(
1-\frac{1}{16\pi}
\right)=0.
\end{equation}
Using
$h_0=(\rho_\perp/\rho_0)e^{-2X_{\rm lock}}$,
we obtain an explicit expression
for the control curve:
\begin{equation}
\label{eq:fig3_control_explicit}
\boxed{
\frac{T_{\rm control}}{\rho_0}
=
\left[
4X_{\rm lock}
-2\ln\left(
\frac{\rho_\perp}{\rho_0}
\right)
-38\ln\left(
1-\frac{1}{16\pi}
\right)
\right]^{-1}.
}
\end{equation}
This expression determines the
green curve in Fig.~\ref{fig:domains_supp}(b) from
the uniform GL minima and their
relaxed transverse curvatures.

For temperatures below this curve,
the initial RG flow reaches the
locking scale while satisfying
\begin{equation}
\tau s_{\rm match}<\frac14.
\end{equation}
Along the control curve, the
renormalized stiffness obeys
\begin{equation}
\frac{\rho(s_{\rm match})}{\rho_0}
=
1-\frac{1}{16\pi}
\simeq0.9801.
\end{equation}
The corresponding separation from
the isotropic strong-fluctuation
scale is
\begin{equation}
\frac{s_{\rm match}}
{\ln(\xi_{\SO(3)}/a_0)}
=
\frac{1}{16\pi}.
\end{equation}
The threshold $1/4$ provides a
conservative perturbative criterion
for the scale separation.
The resulting control curve
characterizes the reliability of
the smooth-frame matching procedure.

For $\rho_\perp/\rho_0\simeq1$,
Eq.~\eqref{eq:fig3_control_explicit}
simplifies to
\begin{equation}
\frac{T_{\rm control}}{\rho_0}
\simeq
\frac{1}{4X_{\rm lock}+0.7636}.
\end{equation}
As $\gamma_4$ decreases,
the relaxed transverse curvature
$c_{\perp,0}^{\rm rel}$ decreases
and the bare locking length grows.
The controlled locking window
therefore shifts toward lower
temperatures.
In the limit $\gamma_4\to0^+$,
\begin{equation}
c_{\perp,0}^{\rm rel}\to0,
\qquad
X_{\rm lock}\to\infty,
\qquad
T_{\rm control}\to0.
\end{equation}
This limiting behavior connects
the anisotropy-locked regime
continuously to the exact SU(2)
reference point.

The shaded region in Fig.~\ref{fig:domains_supp}(b)
identifies parameters for which
the LC orientation becomes locked
before nonlinear SO(3) fluctuations
reach strong coupling.
It provides the controlled
starting point for the finite-temperature
ordering analysis.
The thermodynamic coexistence of
LC long-range order and PDW
quasi-long-range order is determined
by the domain-wall and BKT conditions
developed in Sec.~VI.

At the matching scale
$b=L_{\rm match}$, the transverse
LC modes acquire a restoring energy
comparable to the running gradient
energy.
The smooth-frame RG is then
matched to the effective phase theory.
The residual transverse fluctuations
are integrated out using the
renormalized stiffnesses and the
cutoff $\Lambda_b\sim L_{\rm match}^{-1}$.
This procedure supplies the
initial phase stiffness for the
BKT analysis in Sec.~VI.

\section{BKT matching and finite-temperature coexistence}

We derive the effective PDW phase theory in the
anisotropy-locked regime and establish the conditions
for its coexistence with LC long-range order.
The analysis begins by integrating out the massive
LC-orientation fluctuations at the matching scale
$L_{\rm match}$ obtained in Sec.~V.
The resulting compact phase theory provides the
initial conditions for the BKT renormalization-group
flow. We subsequently examine LC domain walls
and the coupling between the two ordering sectors.

\subsection{Gaussian elimination of the locked LC modes}

We consider fluctuations around a selected
anisotropy minimum $\hat{\bm n}_{{\rm LC},0}$.
At the matching scale, the two transverse
LC-orientation modes have a finite restoring
curvature. We introduce local orthonormal vectors
$(\bm e_1,\bm e_2)$ and parametrize the LC direction as
\begin{equation}
\hat{\bm n}_{\rm LC}
=\sqrt{1-|\bm\vartheta|^2}\,
\hat{\bm n}_{{\rm LC},0}
+\vartheta_1\bm e_1+\vartheta_2\bm e_2,
\end{equation}
where $\bm\vartheta=(\vartheta_1,\vartheta_2)$.
The local reference basis is chosen such that
$\bm A_{\rm geo}=0$ at $\bm\vartheta=0$.

The geometric connection derived in Sec.~IV
has the expansion
\begin{equation}
\label{eq:VI_local_connection}
\begin{aligned}
A_{{\rm geo},i}
={}&\frac12
\left(
\vartheta_1\partial_i\vartheta_2
-\vartheta_2\partial_i\vartheta_1
\right)\\
&+O(\vartheta^3\partial_i\vartheta).
\end{aligned}
\end{equation}
The anisotropy potential becomes
\begin{equation}
V_{\rm ani}
=\frac{c_\perp}{2}|\bm\vartheta|^2
+O(|\bm\vartheta|^3),
\end{equation}
where $c_\perp>0$ is the transverse
locking curvature.

All coefficients in the following Gaussian
calculation are evaluated at the matching cutoff
$\Lambda_{\rm match}\sim L_{\rm match}^{-1}$.
We denote these running coefficients by
$\rho_s^{\rm b}$, $\rho_\perp^{\rm b}$, and
$c_\perp^{\rm b}$.

For a slowly varying PDW phase, introduce
\begin{equation}
\bm q=\nabla\phi_{\rm P}-\bm A_{\rm em}.
\end{equation}
Expanding the frame free energy to quadratic
order in $\bm\vartheta$ gives
\begin{equation}
\label{eq:VI_gaussian_action}
\begin{aligned}
\mathcal F^{(2)}[\bm\vartheta;\bm q]
={}&\frac{\rho_s^{\rm b}}{2}
\int d^2x\,|\bm q|^2\\
&+\frac12
\int d^2x\,
\sum_{a=1}^2
\vartheta_a
\left(
-\rho_\perp^{\rm b}\nabla^2
+c_\perp^{\rm b}
\right)\vartheta_a\\
&+\frac{\rho_s^{\rm b}}{2}
\int d^2x\,
\bm q\cdot
\left(
\vartheta_1\nabla\vartheta_2
-\vartheta_2\nabla\vartheta_1
\right).
\end{aligned}
\end{equation}
The geometric coupling in the last term
encodes the response of the LC orientation
to the PDW phase gradient.
The quadratic expansion retains the leading
contributions to the long-wavelength
phase stiffness.

To evaluate this response, we first
consider a uniform test gradient $\bm q$.
After Fourier transformation, the transverse
fluctuations are governed by the Hermitian
matrix
\begin{equation}
\label{eq:VI_fluctuation_matrix}
\mathsf H(\bm k;\bm q)
=
\begin{pmatrix}
D_{\bm k}&i\rho_s^{\rm b}\bm q\cdot\bm k\\
-i\rho_s^{\rm b}\bm q\cdot\bm k&D_{\bm k}
\end{pmatrix},
\end{equation}
where
\begin{equation}
D_{\bm k}
=\rho_\perp^{\rm b}|\bm k|^2+c_\perp^{\rm b}.
\end{equation}
Its eigenvalues are
\begin{equation}
\varepsilon_\pm(\bm k)
=D_{\bm k}
\pm\rho_s^{\rm b}\bm q\cdot\bm k.
\end{equation}

Integrating out the two real transverse
fields yields
\begin{equation}
\label{eq:VI_gaussian_determinant}
\begin{aligned}
\mathcal F_{\rm eff}(\bm q)
-\mathcal F_{\rm eff}(0)=\frac{\rho_s^{\rm b}}{2}
|\Omega|\,|\bm q|^2+\frac{T|\Omega|}{2}
\int_{|\bm k|<\Lambda_{\rm match}}
\frac{d^2k}{(2\pi)^2}
\ln\left[
1-\frac{
(\rho_s^{\rm b}\bm q\cdot\bm k)^2
}{
D_{\bm k}^2
}
\right]
+O(q^4,\nabla q),
\end{aligned}
\end{equation}
where $|\Omega|$ is the system area.
The residual momentum cutoff
$\Lambda_{\rm match}$ separates this
Gaussian calculation from the
short-wavelength RG flow in Sec.~V.

Expanding the logarithm to second order
in $\bm q$ and using the angular average
\begin{equation}
\left\langle
(\bm q\cdot\bm k)^2
\right\rangle_{\hat{\bm k}}
=\frac12|\bm q|^2|\bm k|^2,
\end{equation}
we obtain
\begin{equation}
\label{eq:VI_matched_stiffness}
\rho_s^{\rm match}
=\rho_s^{\rm b}+\delta\rho_s,
\end{equation}
with
\begin{equation}
\delta\rho_s
=-\frac{T(\rho_s^{\rm b})^2}{2}
\int_{|\bm k|<\Lambda_{\rm match}}
\frac{d^2k}{(2\pi)^2}
\frac{|\bm k|^2}{
\left(
\rho_\perp^{\rm b}|\bm k|^2
+c_\perp^{\rm b}
\right)^2
}.
\end{equation}
The negative correction shows that
thermal fluctuations of the massive
LC-orientation modes reduce the
effective PDW phase stiffness.

Introducing the residual transverse
correlation length
\begin{equation}
L_{\rm res}
=\sqrt{\frac{\rho_\perp^{\rm b}}{c_\perp^{\rm b}}},
\end{equation}
the momentum integral can be
evaluated analytically:
\begin{equation}
\begin{aligned}
\int_{|\bm k|<\Lambda_{\rm match}}
\frac{d^2k}{(2\pi)^2}
\frac{|\bm k|^2}{D_{\bm k}^2}=
\frac{
\ln(1+\Lambda_{\rm match}^2L_{\rm res}^2)
+(1+\Lambda_{\rm match}^2L_{\rm res}^2)^{-1}
-1
}{
4\pi(\rho_\perp^{\rm b})^2
}.
\end{aligned}
\end{equation}
This expression determines the
Gaussian matching correction
in Eq.~\eqref{eq:VI_matched_stiffness}.

The expansion is controlled by
\begin{equation}
\frac{T}{\rho_s^{\rm b}}\ll1,
\qquad
|\delta\rho_s|\ll\rho_s^{\rm b},
\qquad
c_\perp^{\rm b}>0,
\qquad
L_{\rm match}\ll\xi_{\SO(3)}.
\end{equation}
These conditions correspond to the
weak-fluctuation locking regime
established in Sec.~V.

For phase variations on scales larger
than $L_{\rm match}$, the resulting
local free energy is
\begin{equation}
\mathcal F_{\rm phase}
=\frac{\rho_s^{\rm match}}{2}
\int d^2x\,
|\nabla\phi_{\rm P}-\bm A_{\rm em}|^2
+\cdots.
\end{equation}
The omitted terms contain higher
spatial derivatives, with corrections
controlled by $L_{\rm res}^2\nabla^2$.

The microscopic charge U(1) symmetry
preserves the continuous phase
degree of freedom.
The phase remains compact,
$\phi_{\rm P}\equiv\phi_{\rm P}+2\pi$.
Its topological sectors are included
in the effective BKT theory below.

\subsection{Compact PDW phase and BKT renormalization}

After controlled LC-orientation locking,
we consider a single ordered LC domain.
The local reference basis can then be
chosen constant at long wavelengths,
giving $\bm A_{\rm geo}=0$.
The effective theory is defined at
the cutoff $L_{\rm match}$ and has
the compact phase free energy
\begin{equation}
\label{eq:VI_compact_phase}
\begin{aligned}
\mathcal F_{\rm BKT}
={}&\frac{\rho_s^{\rm match}}{2}
\int_{\Omega_{\rm match}}d^2x\,
|\nabla\phi_{\rm P}-\bm A_{\rm em}|^2+\sum_jE_{c,|q_j|}^{\rm match},
\end{aligned}
\end{equation}
where $\Omega_{\rm match}$ excludes
the resolved defect cores.
The phase satisfies
\begin{equation}
\phi_{\rm P}\equiv\phi_{\rm P}+2\pi,
\qquad
\oint_{C_j}
\nabla\phi_{\rm P}\cdot d\bm l
=2\pi q_j,
\qquad q_j\in\mathbb Z.
\end{equation}
Each contour $C_j$ surrounds
one defect core.
The matched core energy
$E_{c,|q_j|}^{\rm match}$
incorporates the amplitude and frame
reconstruction below $L_{\rm match}$.

We first consider the neutral limit,
$\bm A_{\rm em}=0$.
The compact phase can be decomposed as
\begin{equation}
\phi_{\rm P}
=\phi_{\rm sw}+\phi_{\rm v},
\end{equation}
where $\phi_{\rm sw}$ describes
smooth phase fluctuations and
$\phi_{\rm v}$ contains the
integer winding sectors:
\begin{equation}
\nabla\times\nabla\phi_{\rm v}
=
2\pi\hat{\bm z}
\sum_jq_j
\delta^{(2)}(\bm x-\bm r_j).
\end{equation}
For a neutral collection of defects,
$\sum_jq_j=0$, the logarithmic
interaction energy is
\begin{equation}
\label{eq:VI_vortex_interaction}
\begin{aligned}
\mathcal F_{\rm v}
={}&\sum_jE_{c,|q_j|}^{\rm match}-2\pi\rho_s^{\rm match}
\sum_{i<j}q_iq_j
\ln\frac{|\bm r_i-\bm r_j|}
{L_{\rm match}}.
\end{aligned}
\end{equation}
For example, a unit vortex--antivortex
pair separated by
$d\gg L_{\rm match}$ has energy
\begin{equation}
\mathcal F_{\rm pair}
=2E_{c,1}^{\rm match}
+2\pi\rho_s^{\rm match}
\ln\frac{d}{L_{\rm match}}.
\end{equation}

At low defect density, the
partition function is represented
by the neutral two-dimensional
Coulomb gas:
\begin{equation}
\label{eq:VI_coulomb_gas}
\begin{aligned}
\frac{Z_{\rm BKT}}{Z_{\rm sw}}
={}&
\sum_{N_+,N_-=0}^{\infty}
\frac{
y_{\rm v}(0)^{N_++N_-}
\delta_{N_+,N_-}
}{
N_+!N_-!
}\\
&\times
\prod_{j=1}^{N_++N_-}
\int\frac{d^2r_j}{L_{\rm match}^2}\\
&\times
\exp\left[
2\pi k_{\rm BKT}(0)
\sum_{i<j}q_iq_j
\ln\frac{|\bm r_i-\bm r_j|}
{L_{\rm match}}
\right].
\end{aligned}
\end{equation}
Here
\begin{equation}
k_{\rm BKT}(0)
=\frac{\rho_s^{\rm match}}{T},
\qquad
y_{\rm v}(0)\propto
\exp\left(
-\frac{E_{c,1}^{\rm match}}{T}
\right).
\end{equation}
The fugacity includes the
nonuniversal core contribution
and the corresponding short-distance
statistical measure.
The integration domain is restricted
to core separations larger than
$L_{\rm match}$.

The PDW correlation function follows
directly from the fixed-domain
order parameter.
In the local frame of Sec.~IV,
\begin{equation}
\Delta_\alpha(\bm x)
=m_{\rm P}
z_\alpha(\hat{\bm n}_{{\rm LC},0})
e^{i\phi_{\rm P}(\bm x)},
\end{equation}
where
\begin{equation}
z_\alpha(\hat{\bm n}_{{\rm LC},0})
=e_{1\alpha}+ie_{2\alpha}
\end{equation}
is constant within the selected domain.
The long-distance PDW correlations
are therefore governed by
the common phase fluctuations.

In the Gaussian phase sector,
\begin{equation}
\left\langle
|\phi_{{\rm P},\bm k}|^2
\right\rangle
=\frac{T}{
\rho_s^{\rm match}|\bm k|^2
}.
\end{equation}
The phase-difference variance becomes
\begin{equation}
\label{eq:VI_phase_variance}
\begin{aligned}
&\left\langle
[\phi_{\rm P}(\bm r)-\phi_{\rm P}(0)]^2
\right\rangle\\
&=
\frac{2T}{\rho_s^{\rm match}}
\int_{|\bm k|<L_{\rm match}^{-1}}
\frac{d^2k}{(2\pi)^2}
\frac{1-\cos(\bm k\cdot\bm r)}
{|\bm k|^2}\\
&=
\frac{T}{\pi\rho_s^{\rm match}}
\ln\frac{|\bm r|}{L_{\rm match}}
+O(1),
\qquad |\bm r|\gg L_{\rm match}.
\end{aligned}
\end{equation}
Using the Gaussian identity
\begin{equation}
\left\langle
e^{i[\phi_{\rm P}(0)-\phi_{\rm P}(\bm r)]}
\right\rangle
=
\exp\left[
-\frac12
\left\langle
[\phi_{\rm P}(\bm r)-\phi_{\rm P}(0)]^2
\right\rangle
\right],
\end{equation}
we obtain the algebraic correlation
function
\begin{equation}
\left\langle
\Delta_\alpha^*(\bm r)
\Delta_\alpha(0)
\right\rangle
\propto
|\bm r|^{-T/(2\pi\rho_s^{\rm match})}
\end{equation}
within the Gaussian approximation.

The compact phase theory additionally
contains the integer winding sectors.
Their renormalization determines the
long-distance phase stiffness
and the stability of algebraic
PDW correlations.

We introduce the BKT logarithmic scale
\begin{equation}
s_{\rm BKT}
=\ln\frac{L_{\rm RG}}{L_{\rm match}}
=s_{\rm RG}-s_{\rm match}.
\end{equation}
The initial condition is
$s_{\rm BKT}=0$ at the matching
length $L_{\rm match}$.

Under an infinitesimal rescaling,
the logarithmic energy of a unit
defect contributes
$\pi k_{\rm BKT}\,ds_{\rm BKT}$,
while its two-dimensional
position measure contributes
$2\,ds_{\rm BKT}$.
The resulting fugacity flow is
\begin{equation}
\frac{dy_{\rm v}}{ds_{\rm BKT}}
=
(2-\pi k_{\rm BKT})y_{\rm v}
+O(y_{\rm v}^3).
\end{equation}

The stiffness flow can be derived
from the response to a uniform
phase twist $\bm q$.
A neutral dipole with separation
vector $\bm d$ couples to the twist
through
\begin{equation}
\delta\mathcal F_{\rm dip}
=-2\pi\rho_s\,
\bm q\cdot(\hat{\bm z}\times\bm d),
\end{equation}
with the sign fixed by the
dipole orientation convention.
Expanding the dipole contribution
to quadratic order in $\bm q$ gives
\begin{equation}
\begin{aligned}
\frac{\delta\mathcal F}{|\Omega|}
={}&-
\frac{
T y_{\rm v}^2(2\pi k_{\rm BKT})^2
}{
2L_{\rm match}^4
}\\
&\times
\int_{\rm shell}d^2d\,
[\bm q\cdot(\hat{\bm z}\times\bm d)]^2,
\end{aligned}
\end{equation}
where the dipole shell is
\begin{equation}
L_{\rm match}
<|\bm d|<
L_{\rm match}e^{ds_{\rm BKT}}.
\end{equation}
The angular integral yields
\begin{equation}
\frac{\delta\mathcal F}{|\Omega|}
=
-2\pi^3T k_{\rm BKT}^2
y_{\rm v}^2|\bm q|^2\,ds_{\rm BKT}.
\end{equation}
Comparing this result with
\begin{equation}
\frac{\delta\mathcal F}{|\Omega|}
=\frac{T}{2}
\delta k_{\rm BKT}|\bm q|^2
\end{equation}
gives the standard dilute-gas
stiffness renormalization.

The leading BKT equations are
therefore
\begin{equation}
\label{eq:VI_BKT_RG}
\begin{aligned}
\frac{d k_{\rm BKT}^{-1}}{ds_{\rm BKT}}
&=4\pi^3y_{\rm v}^2
+O(y_{\rm v}^4),\\
\frac{dy_{\rm v}}{ds_{\rm BKT}}
&=(2-\pi k_{\rm BKT})y_{\rm v}
+O(y_{\rm v}^3).
\end{aligned}
\end{equation}
The initial values are
\begin{equation}
k_{\rm BKT}(0)
=\frac{\rho_s^{\rm match}}{T},
\qquad
y_{\rm v}(0)\propto
e^{-E_{c,1}^{\rm match}/T}.
\end{equation}

In the BKT quasi-long-range-ordered
regime, the fugacity flows toward zero
and the phase stiffness approaches
a finite long-distance value:
\begin{equation}
\rho_s^{\rm R}
=T k_{\rm BKT}(\infty).
\end{equation}
The PDW correlation function
then takes the asymptotic form
\begin{equation}
\left\langle
\Delta_\alpha^*(\bm r)
\Delta_\alpha(0)
\right\rangle
\sim
|\bm r|^{-\eta_{\rm BKT}(T)},
\end{equation}
with
\begin{equation}
\eta_{\rm BKT}(T)
=\frac{T}{2\pi\rho_s^{\rm R}}.
\end{equation}
For a continuous BKT transition,
the universal stiffness condition is
\begin{equation}
\rho_s^{\rm R}(T_{\rm BKT}^{-})
=\frac{2T_{\rm BKT}}{\pi}.
\end{equation}

The matching procedure identifies
the phase stiffness and core fugacity
at the same coarse-graining scale.
The core structure may involve
local amplitude suppression or
frame reconstruction, as discussed
in the vortex analysis of Sec.~VII.
The BKT equations determine the
long-distance phase behavior from
these matched initial conditions.

\subsection{LC domains, domain walls, and coupled defects}

We next examine the discrete
LC-orientation sector.
For $\gamma_4>0$ within the positive-$w$
parameter regime, the anisotropy
selects eight CFP orientations,
\begin{equation}
\hat{\bm n}_{{\rm LC},\bm s}
=\frac{(s_1,s_2,s_3)}{\sqrt3},
\qquad s_\alpha=\pm1.
\end{equation}
The stability of LC long-range
order depends on the energetic
cost of domain walls separating
these orientations.

We first derive the wall profile
within the fixed-shape frame theory.
A representative wall connecting
two neighboring CFP orientations
can be parametrized as
\begin{equation}
\hat{\bm n}_{\rm LC}(x)
=
\left(
\sin\theta(x),
\frac{\cos\theta(x)}{\sqrt2},
\frac{\cos\theta(x)}{\sqrt2}
\right).
\end{equation}
The boundary values are
\begin{equation}
\theta(\pm\infty)=\pm\theta_0,
\qquad
\theta_0=\arcsin\frac1{\sqrt3}.
\end{equation}
Along this path, the anisotropy
potential reduces to
\begin{equation}
V_{\rm ani}(\theta)
=
\frac{\Gamma_{\rm ani}}6
(1-3\sin^2\theta)^2.
\end{equation}
The one-dimensional wall energy is
\begin{equation}
\mathcal F_{\rm wall}
=
\int dx
\left[
\frac{\rho_\perp}{2}
\left(\frac{d\theta}{dx}\right)^2
+V_{\rm ani}(\theta)
\right].
\end{equation}
Its Euler--Lagrange equation is
\begin{equation}
\rho_\perp\theta''
=\frac{dV_{\rm ani}}{d\theta}.
\end{equation}
Multiplying by $\theta'$ and using
the asymptotic boundary conditions
gives the first integral
\begin{equation}
\frac{\rho_\perp}{2}
(\theta')^2=V_{\rm ani}(\theta).
\end{equation}

The resulting wall profile is
\begin{equation}
\label{eq:VI_domain_wall}
\tan\theta(x)
=
\frac1{\sqrt2}
\tanh\left(
\frac{x}{2L_{\rm lock}^{\rm rigid}}
\right),
\end{equation}
where
\begin{equation}
L_{\rm lock}^{\rm rigid}
=
\sqrt{\frac{3\rho_\perp}
{8\Gamma_{\rm ani}}}.
\end{equation}
The corresponding wall tension is
\begin{equation}
\label{eq:VI_wall_tension}
\boxed{
\tau_1=
\sqrt{\frac{\rho_\perp\Gamma_{\rm ani}}3}
\left(
\sqrt2-\arcsin\frac1{\sqrt3}
\right)>0.
}
\end{equation}
Equivalently, it follows from
\begin{equation}
\tau_1
=
\int_{-\theta_0}^{\theta_0}
d\theta\,
\sqrt{2\rho_\perp V_{\rm ani}(\theta)}.
\end{equation}

The wall path also minimizes
the fixed-shape directional energy
between these neighboring domains.
For a fixed value
$n_{{\rm LC},1}=\sin\theta$,
the quartic potential is minimized at
\begin{equation}
n_{{\rm LC},2}^2
=n_{{\rm LC},3}^2
=\frac{\cos^2\theta}{2}.
\end{equation}
The sphere metric satisfies
$ds^2\geq d\theta^2$.
Both bounds are saturated along
the representative trajectory.
This establishes the minimum
nearest-domain wall within the
fixed-shape model when the
PDW phase can adjust freely.

To incorporate amplitude and
shear relaxation, we minimize
the full nine-component matrix
free energy along the wall.
The corresponding Euler--Lagrange
equation is
\begin{equation}
K\frac{d^2M}{dx^2}
=\frac{\partial V_{\rm loc}}{\partial M}.
\end{equation}
Using the parameters of Fig.~3 of the main text,
we obtain the bare wall tensions
\begin{equation}
\begin{aligned}
\tau_{201}&=0.02088499,\\
\tau_{401}&=0.02088644,
\end{aligned}
\end{equation}
from discretizations with
201 and 401 spatial points,
respectively.
The fixed-shape continuum result is
\begin{equation}
\tau_1=0.02098225.
\end{equation}
The close agreement confirms that
the fixed-shape solution accurately
captures the wall energy in this
parameter regime.

The relaxed wall also preserves
the full-rank structure.
The minimum singular value satisfies
\begin{equation}
\min_x\sigma_{\min}[M(x)]
=0.567206>0
\end{equation}
on both numerical grids.
These results demonstrate that
neighboring CFP domains can be
connected by a smooth full-rank
configuration.

The massive amplitude and shear
recovery lengths are
\begin{equation}
\xi_\nu=\sqrt{\frac K{H_\nu}},
\qquad
\nu=A,E,T_2,
\end{equation}
at the SU(2)-symmetric reference point.
Their separation from the
LC locking length supports the
local frame description.
Static relaxation of these modes
produces the corrected domain-wall
profile and tension.

The PDW phase can adjust to the
spatial variation of the LC orientation
through the geometric connection.
For an open wall with freely
adjustable endpoint phases,
the local phase-gradient energy
is minimized by
\begin{equation}
\partial_x\phi_{\rm P}
=-A_{{\rm geo},x}
\end{equation}
in the neutral limit.

For a closed domain-wall network,
the geometric connection can produce
a nontrivial phase holonomy:
\begin{equation}
\Delta\phi_{\rm P}
=
-\oint\bm A_{\rm geo}\cdot d\bm l
\pmod{2\pi}.
\end{equation}
Using the curvature relation
derived in Sec.~IV,
\begin{equation}
\Delta\phi_{\rm P}
=-\chi_{\det}\Omega
\pmod{2\pi},
\end{equation}
where $\Omega$ is the oriented
solid angle enclosed by the
LC-orientation texture.
This establishes a geometric
coupling between LC domain
configurations and the PDW phase.

At finite temperature, domain-wall
fluctuations renormalize the wall tension.
We denote the corresponding positive
matched tension by $\tau_{\rm ren}$.
To establish a sufficient condition
for LC domain order, we use a
Peierls contour estimate on a
coarse-grained lattice with spacing
$L_{\rm match}$.

Consider a closed domain contour
consisting of $N$ coarse-grained
segments.
Let its energy satisfy
\begin{equation}
E_N\geq
N\tau_{\rm ren}L_{\rm match}.
\end{equation}
Suppose the number of such contours
surrounding a fixed point is bounded by
\begin{equation}
\mathcal N_N
\leq C\mu_{\rm cont}^{N},
\end{equation}
where $C$ and $\mu_{\rm cont}$
are positive constants determined
by the contour counting.

The thermal contour sum then obeys
\begin{equation}
\begin{aligned}
\mathcal P_{\rm wall}
\leq C\sum_{N\geq N_0}
\exp\Bigg[
-N\bigg(
\frac{\tau_{\rm ren}L_{\rm match}}{T}
-\ln\mu_{\rm cont}
\bigg)
\Bigg].
\end{aligned}
\end{equation}
The sum converges under the
sufficient low-temperature condition
\begin{equation}
\label{eq:VI_LC_order_condition}
\boxed{
T\ln\mu_{\rm cont}
<\tau_{\rm ren}L_{\rm match}.
}
\end{equation}
This criterion identifies a
regime of dilute domain walls
and stable discrete LC order.

The domain-wall and PDW phase
sectors are coupled through the
full-rank frame.
Their coupling can also be
derived from amplitude relaxation.
Define the two-dimensional
amplitude Hessian
\begin{equation}
H_q=
\frac{\partial^2V_{\rm loc}}
{\partial(m_{\rm P},m_{\rm L})^2}
\end{equation}
at the uniform minimum.
Introduce the gradient invariants
\begin{equation}
h=|\nabla\hat{\bm n}_{\rm LC}|^2,
\qquad
h_{\rm P}
=
|\nabla\phi_{\rm P}
+\bm A_{\rm geo}
-\bm A_{\rm em}|^2,
\end{equation}
and the amplitude-space vectors
\begin{equation}
\bm b=K
\begin{pmatrix}
m_{\rm P}\\m_{\rm L}
\end{pmatrix},
\qquad
\bm c=2K
\begin{pmatrix}
m_{\rm P}\\0
\end{pmatrix}.
\end{equation}
Integrating out the quadratic
amplitude fluctuations generates
the mixed contribution
\begin{equation}
\label{eq:VI_mixed_gradient}
\delta V_{\rm mix}
=
-hh_{\rm P}\,
\bm b^TH_q^{-1}\bm c.
\end{equation}
This term provides an additional
energetic coupling between
LC-orientation textures and
PDW phase gradients.
Together with geometric holonomy,
it controls the interaction between
domain-wall and phase defects.

\subsection{Conditions for finite-temperature coexistence}

We finally combine the scale-matching,
phase-ordering, and domain-ordering
results into a common description
of the finite-temperature coexistence
regime.

The starting point is a stable
full-rank uniform state with
positive amplitude and shear
curvatures.
The corresponding local frame
theory has finite stiffnesses
$\rho_\perp$ and $\rho_s$.
Weak SU(2) symmetry breaking
introduces a transverse LC
locking curvature and selects
the discrete CFP orientations.

The one-loop SO(3) analysis in
Sec.~V establishes the controlled
locking hierarchy
\begin{equation}
a_0,\xi_A,\xi_E,\xi_{T_2}
\ll L_{\rm match}
\ll\xi_{\SO(3)}.
\end{equation}
Within this regime, the massive
LC-orientation fluctuations can
be integrated out.
The resulting compact phase
theory has the matched stiffness
$\rho_s^{\rm match}$ and the
corresponding defect fugacity
$y_{\rm v}(0)$.

PDW quasi-long-range order is
supported when the BKT RG flow
approaches its low-temperature
fixed line:
\begin{equation}
y_{\rm v}(s_{\rm BKT})\longrightarrow0,
\qquad
k_{\rm BKT}(\infty)>0.
\end{equation}
The long-distance PDW correlations
then decay algebraically with
\begin{equation}
\eta_{\rm BKT}(T)
=\frac{T}{2\pi\rho_s^{\rm R}},
\qquad
\rho_s^{\rm R}
=T k_{\rm BKT}(\infty).
\end{equation}

LC long-range order is supported
by the discrete anisotropy-selected
domains when the renormalized
domain-wall tension satisfies
the contour criterion
\begin{equation}
T\ln\mu_{\rm cont}
<\tau_{\rm ren}L_{\rm match}.
\end{equation}
The two conditions are evaluated
within the same matched frame
theory, including the geometric
coupling between LC orientation
and PDW phase.

Their simultaneous realization
defines a regime with
"$\text{LC long-range order}+
\text{PDW quasi-long-range order}$".
The LC sector selects one of
the discrete CFP domains,
while the PDW sector retains
algebraically decaying charge-U(1)
correlations.

The full-rank condition in this
finite-temperature description
characterizes the underlying
local amplitude structure.
The thermodynamic order is
distinguished by the discrete
LC expectation value and the
long-distance PDW correlation
function. In particular, within
strictly two-dimensional
charge-U(1)-symmetric theory,
the primary PDW order has
quasi-long-range order.

The two ordering mechanisms
also admit distinct thermal
evolution.
A regime with ordered LC
domains and short-range PDW
correlations can occur when
the BKT sector disorders first.
When LC domains proliferate,
the PDW correlations depend on
the coupled domain and phase
configurations.
The relative transition scales
are governed by the matched
domain-wall tension, phase
stiffness, and defect energies.

These results establish the
finite-temperature framework
used in the main text.
The coexistence of CFP
long-range order and PDW
quasi-long-range order follows
from the combined effects of
anisotropy locking, controlled
frame fluctuations, and
BKT phase coherence.

\section{Vorticity parity, PDW chirality, and LC skyrmion topology}

We establish the topological constraints on
triple-$M$ chiral PDW vortices and their
connection to LC textures.
We first examine the topology of the full-rank
order-parameter matrix and then derive the
stronger constraint imposed by nonzero PDW
chirality. The geometric structure of the
PDW frame further relates the vorticity to
the chirality skyrmion charge.
Finally, we show how the full-rank condition
establishes a topological correspondence
between the PDW chirality and LC orientations.

\subsection{Boundary condition and full-rank topology}

Consider a continuous order-parameter matrix
defined on a disk $D^2$:
\begin{equation}
M(\bm x)=
\begin{pmatrix}
\bm a^T(\bm x)\\
\bm b^T(\bm x)\\
\bm L^T(\bm x)
\end{pmatrix},
\qquad
\bm a=\Re\bm\Delta,\quad
\bm b=\Im\bm\Delta.
\end{equation}
The PDW chirality vector is
\begin{equation}
\bm C_{\rm P}=\bm a\times\bm b,
\end{equation}
and the determinant satisfies
\begin{equation}
\det M=\bm L\cdot\bm C_{\rm P}.
\end{equation}

For a PDW vortex with integer vorticity
$n$, we impose the far-field boundary
condition
\begin{equation}
\label{eq:VII_boundary}
M_\infty(\theta_{\rm az})
=
R_z(n\theta_{\rm az})
\operatorname{diag}
(m_{\rm P},m_{\rm P},m_{\rm L})R_0,
\end{equation}
where $m_{\rm P},m_{\rm L}>0$ and
$R_0\in\mathrm O(3)$ is a fixed
orthogonal matrix.
The azimuthal angle $\theta_{\rm az}$
increases counterclockwise along
the disk boundary, and
\begin{equation}
R_z(\varphi)=
\begin{pmatrix}
\cos\varphi&-\sin\varphi&0\\
\sin\varphi&\cos\varphi&0\\
0&0&1
\end{pmatrix}.
\end{equation}
The corresponding PDW amplitudes obey
\begin{equation}
\bm\Delta_\infty(\theta_{\rm az})
=e^{in\theta_{\rm az}}\bm\Delta_0.
\end{equation}
The far-field LC orientation and
PDW chirality direction are fixed.

We first consider configurations with
\begin{equation}
\det M(\bm x)\neq0,
\qquad \bm x\in D^2.
\end{equation}
The determinant sign
\begin{equation}
\chi_{\det}=\operatorname{sgn}(\det M)
\end{equation}
is constant throughout the disk.

The polar decomposition gives
\begin{equation}
M=SO,
\qquad
S=(MM^T)^{1/2},
\qquad
O=S^{-1}M,
\end{equation}
where $S$ is positive definite
and $O\in\mathrm O(3)$.
The continuous family
\begin{equation}
M_s=[(1-s)S+sI_3]O,
\qquad 0\leq s\leq1,
\end{equation}
preserves the rank and determinant
sign of $M$.
It deforms every full-rank matrix
continuously into its orthogonal factor.

Each fixed-determinant-sign component
of the full-rank matrix space is
therefore homotopy equivalent to
$\SO(3)$.

For the boundary condition in
Eq.~\eqref{eq:VII_boundary}, the
orthogonal factor is
\begin{equation}
O_\infty(\theta_{\rm az})
=R_z(n\theta_{\rm az})R_0.
\end{equation}
Right multiplication by $R_0^T$
reduces this boundary loop to
$R_z(n\theta_{\rm az})\in\SO(3)$.

Under the double covering
$SU(2) \to SO(3)$, this loop
has the lift
\begin{equation}
U_n(\theta_{\rm az})
=
\exp\left(
-\frac{in\theta_{\rm az}}2\tau_z
\right).
\end{equation}
After one circuit,
\begin{equation}
U_n(2\pi)=(-1)^nU_n(0).
\end{equation}
For odd $n$, the lifted path
ends at the antipodal point.
The corresponding boundary loop
represents the nontrivial element of
\begin{equation}
\pi_1[\SO(3)]=\mathbb Z_2.
\end{equation}
A continuous extension over the disk
must therefore leave the full-rank
matrix space at some point.
Consequently,
\begin{equation}
\boxed{
n\ \mathrm{odd}
\quad\Longrightarrow\quad
\exists\,\bm x_*\in D^2:
\det M(\bm x_*)=0.
}
\end{equation}

For even $n$, the lifted path is
closed and contractible in $SU(2)$.
The boundary loop consequently admits
a continuous extension in the
orthogonal frame space.
Multiplication by the positive
amplitude matrix gives a full-rank
extension satisfying
Eq.~\eqref{eq:VII_boundary}.
Thus, even vorticity admits
continuous full-rank configurations.

\subsection{Topology of the PDW chirality}

We now derive the topological constraint
directly from the PDW components.
Define the rectangular matrix
\begin{equation}
P=
\begin{pmatrix}
\bm a^T\\
\bm b^T
\end{pmatrix}
\in\mathbb R^{2\times3}.
\end{equation}
Its Gram matrix is
\begin{equation}
PP^T=
\begin{pmatrix}
|\bm a|^2&\bm a\cdot\bm b\\
\bm a\cdot\bm b&|\bm b|^2
\end{pmatrix}.
\end{equation}
The determinant satisfies
\begin{align}
\det(PP^T)
&=|\bm a|^2|\bm b|^2
-(\bm a\cdot\bm b)^2\\
&=|\bm a\times\bm b|^2\\
&=|\bm C_{\rm P}|^2.
\end{align}
Therefore,
\begin{equation}
|\bm C_{\rm P}|>0
\quad\Longleftrightarrow\quad
\operatorname{rank}P=2.
\end{equation}
Nonzero PDW chirality is equivalent
to linear independence of the two
PDW quadratures.

For a rank-two PDW matrix,
$PP^T$ is positive definite.
We introduce its orthonormalized form
\begin{equation}
\widetilde P=(PP^T)^{-1/2}P.
\end{equation}
By construction,
\begin{equation}
\widetilde P\widetilde P^T=I_2.
\end{equation}
The two rows of $\widetilde P$
define orthonormal vectors
$\bm t_1$ and $\bm t_2$.

To determine their orientation,
write
\begin{equation}
B=(PP^T)^{-1/2}.
\end{equation}
Then
\begin{align}
\bm t_1&=B_{11}\bm a+B_{12}\bm b,\\
\bm t_2&=B_{21}\bm a+B_{22}\bm b.
\end{align}
Their cross product is
\begin{align}
\bm t_1\times\bm t_2
&=\det(B)\,\bm a\times\bm b\\
&=\frac{\bm C_{\rm P}}{|\bm C_{\rm P}|}
\equiv\hat{\bm n}_{\rm C},
\end{align}
where
\begin{equation}
\det B
=[\det(PP^T)]^{-1/2}
=\frac1{|\bm C_{\rm P}|}.
\end{equation}

Thus, every PDW configuration
with nonzero chirality defines
a proper orthogonal frame
\begin{equation}
R_{\rm P}=
\begin{pmatrix}
\bm t_1^T\\
\bm t_2^T\\
\hat{\bm n}_{\rm C}^T
\end{pmatrix}
\in\SO(3).
\end{equation}

The continuous deformation
\begin{equation}
P_s=(PP^T)^{-s/2}P,
\qquad 0\leq s\leq1,
\end{equation}
preserves the rank of $P$.
It connects the original matrix
to its orthonormalized form and
leaves orthonormal two-frames fixed.
This establishes a deformation
retraction onto the Stiefel manifold
$V_2(\mathbb R^3)$.

An oriented orthonormal two-frame
in three dimensions uniquely
determines a proper orthogonal
three-frame through its cross product.
Consequently,
\begin{equation}
V_2(\mathbb R^3)\cong\SO(3),
\end{equation}
and
\begin{equation}
\boxed{
\pi_1
\left[
\left\{
P\in\mathbb R^{2\times3}:
\operatorname{rank}P=2
\right\}
\right]
=\mathbb Z_2.
}
\end{equation}

We next examine the action of the
common PDW phase.
Under
$\bm\Delta\mapsto e^{i\varphi}\bm\Delta$,
the real quadratures transform as
\begin{align}
\bm a&\mapsto
\cos\varphi\,\bm a-\sin\varphi\,\bm b,\\
\bm b&\mapsto
\sin\varphi\,\bm a+\cos\varphi\,\bm b.
\end{align}
In matrix notation,
\begin{equation}
P\mapsto U(\varphi)P,
\qquad
U(\varphi)=
\begin{pmatrix}
\cos\varphi&-\sin\varphi\\
\sin\varphi&\cos\varphi
\end{pmatrix}.
\end{equation}
Since $U(\varphi)\in\SO(2)$,
the orthonormalization is
equivariant:
\begin{align}
\widetilde P'
&=
[U(PP^T)U^T]^{-1/2}UP\\
&=U(PP^T)^{-1/2}P\\
&=U\widetilde P.
\end{align}
The PDW chirality direction remains
unchanged, and the proper frame obeys
\begin{equation}
R_{\rm P}\mapsto R_z(\varphi)R_{\rm P}.
\end{equation}

For a vortex with vorticity $n$,
the boundary frame is therefore
\begin{equation}
R_{{\rm P},\infty}(\theta_{\rm az})
=
R_z(n\theta_{\rm az})R_{{\rm P},0}.
\end{equation}
This loop represents
$n\bmod2$ in $\pi_1[\SO(3)]$.

For odd $n$, the boundary loop is
noncontractible in the space of
nonzero-chirality PDW configurations.
A continuous PDW texture filling
the disk must therefore contain
a point at which its chirality vanishes:
\begin{equation}
\label{eq:VII_chirality_obstruction}
\boxed{
n\ \mathrm{odd}
\quad\Longrightarrow\quad
\exists\,\bm x_*\in D^2:
\bm C_{\rm P}(\bm x_*)=0.
}
\end{equation}
Using
$\det M=\bm L\cdot\bm C_{\rm P}$,
this immediately gives
\begin{equation}
\det M(\bm x_*)=0.
\end{equation}
The loss of PDW chirality is therefore
the stronger topological constraint
underlying the rank reduction
of the combined order parameter.

The condition $\bm C_{\rm P}=0$
requires the two real PDW quadratures
to become linearly dependent.
For a nonzero pairing amplitude
at such a point, the PDW order
can be expressed as
\begin{equation}
\bm\Delta=e^{i\varphi}\bm d,
\qquad
\bm d\in\mathbb R^3.
\end{equation}
The nonzero PDW components then
have relative phases equal to
zero or $\pi$.
Thus, the topological constraint
can be satisfied through a local
loss of chirality while retaining
finite pairing amplitude.

\subsection{Vorticity and PDW chirality skyrmion charge}

We now consider a PDW vortex with
nonzero chirality throughout $D^2$.
The orthonormal frame constructed
above satisfies
\begin{equation}
\bm t_1\times\bm t_2
=\hat{\bm n}_{\rm C}.
\end{equation}
We define its geometric connection
as
\begin{equation}
A_{{\rm C},i}
=\bm t_1\cdot\partial_i\bm t_2,
\qquad i=x,y.
\end{equation}

The orthonormality conditions imply
\begin{equation}
\begin{aligned}
\bm t_1\cdot\partial_i\bm t_1&=0,\\
\bm t_2\cdot\partial_i\bm t_2&=0,\\
\hat{\bm n}_{\rm C}\cdot
\partial_i\hat{\bm n}_{\rm C}&=0.
\end{aligned}
\end{equation}
Introducing
\begin{equation}
\alpha_i=\hat{\bm n}_{\rm C}
\cdot\partial_i\bm t_1,
\qquad
\beta_i=\hat{\bm n}_{\rm C}
\cdot\partial_i\bm t_2,
\end{equation}
we obtain
\begin{align}
\partial_i\bm t_1
&=-A_{{\rm C},i}\bm t_2
+\alpha_i\hat{\bm n}_{\rm C},\\
\partial_i\bm t_2
&=A_{{\rm C},i}\bm t_1
+\beta_i\hat{\bm n}_{\rm C},\\
\partial_i\hat{\bm n}_{\rm C}
&=-\alpha_i\bm t_1-\beta_i\bm t_2.
\end{align}

The curvature of the connection is
\begin{align}
F_{{\rm C},xy}
&=\partial_xA_{{\rm C},y}
-\partial_yA_{{\rm C},x}\\
&=\partial_x\bm t_1\cdot
\partial_y\bm t_2
-\partial_y\bm t_1\cdot
\partial_x\bm t_2\\
&=\alpha_x\beta_y-\alpha_y\beta_x.
\end{align}
The same combination follows from
the derivatives of the chirality
direction:
\begin{align}
&\partial_x\hat{\bm n}_{\rm C}
\times\partial_y\hat{\bm n}_{\rm C}\\
&\quad=
(\alpha_x\beta_y-\alpha_y\beta_x)
\hat{\bm n}_{\rm C}.
\end{align}
Consequently,
\begin{equation}
\label{eq:VII_chirality_curvature}
\boxed{
F_{{\rm C},xy}
=
\hat{\bm n}_{\rm C}\cdot
\left(
\partial_x\hat{\bm n}_{\rm C}
\times
\partial_y\hat{\bm n}_{\rm C}
\right).
}
\end{equation}
This identity relates the curvature
of the PDW frame to the spatial
texture of its chirality direction.

On the disk boundary, the
orthonormal PDW quadratures obey
\begin{align}
\bm t_1(\theta_{\rm az})
&=\cos(n\theta_{\rm az})\bm t_{1,0}
-\sin(n\theta_{\rm az})\bm t_{2,0},\\
\bm t_2(\theta_{\rm az})
&=\sin(n\theta_{\rm az})\bm t_{1,0}
+\cos(n\theta_{\rm az})\bm t_{2,0}.
\end{align}
Differentiation gives
\begin{equation}
\partial_{\theta_{\rm az}}\bm t_2
=n\bm t_1.
\end{equation}
The circulation of the frame
connection is therefore
\begin{align}
\oint_{\partial D^2}
\bm A_{\rm C}\cdot d\bm l
&=
\int_0^{2\pi}
d\theta_{\rm az}\,
\bm t_1\cdot
\partial_{\theta_{\rm az}}\bm t_2\\
&=2\pi n.
\end{align}

Since the PDW chirality remains
nonzero throughout the disk,
the orthonormal frame and its
connection are globally defined.
Applying Stokes' theorem gives
\begin{align}
2\pi n
&=\int_{D^2}d^2x\,F_{{\rm C},xy}\\
&=\int_{D^2}d^2x\,
\hat{\bm n}_{\rm C}\cdot
\left(
\partial_x\hat{\bm n}_{\rm C}
\times
\partial_y\hat{\bm n}_{\rm C}
\right).
\end{align}

We define the PDW chirality
skyrmion charge by
\begin{equation}
\label{eq:VII_QC_definition}
\mathcal Q_{\rm C}
=\frac1{4\pi}
\int_{D^2}d^2x\,
\hat{\bm n}_{\rm C}\cdot
\left(
\partial_x\hat{\bm n}_{\rm C}
\times
\partial_y\hat{\bm n}_{\rm C}
\right).
\end{equation}
Comparison immediately yields
\begin{equation}
\label{eq:VII_vorticity_degree}
\boxed{
\mathcal Q_{\rm C}=\frac n2.
}
\end{equation}

The common PDW phase rotation
preserves $\bm C_{\rm P}$.
The chirality direction is therefore
constant along the prescribed
far-field boundary.
Identifying the boundary points
compactifies the disk:
\begin{equation}
D^2/\partial D^2\simeq S^2.
\end{equation}
The chirality field defines a map
\begin{equation}
\hat{\bm n}_{\rm C}:S^2\to S^2,
\end{equation}
whose degree is the integer
$\mathcal Q_{\rm C}$.

Equation~\eqref{eq:VII_vorticity_degree}
therefore requires even vorticity
for a continuous PDW texture
with nonzero chirality throughout
the disk.
This provides an independent
derivation of the vorticity-parity
constraint.

The factor of two has a
geometric interpretation through
the oriented tangent-frame bundle
\begin{equation}
\SO(2)\hookrightarrow
\SO(3)\longrightarrow S^2.
\end{equation}
The relevant long exact homotopy
sequence is
\begin{equation}
0\longrightarrow
\pi_2(S^2)
\xrightarrow{\partial_*}
\pi_1[\SO(2)]
\longrightarrow
\pi_1[\SO(3)]
\longrightarrow0.
\end{equation}
Using
\begin{equation}
\pi_2(S^2)=\mathbb Z,\qquad
\pi_1[\SO(2)]=\mathbb Z,\qquad
\pi_1[\SO(3)]=\mathbb Z_2,
\end{equation}
the sequence becomes
\begin{equation}
0\longrightarrow
\mathbb Z
\xrightarrow{\times2}
\mathbb Z
\xrightarrow{\bmod2}
\mathbb Z_2
\longrightarrow0.
\end{equation}
The connecting homomorphism
multiplies the sphere degree
by two, reflecting the Euler
number of the tangent bundle
of $S^2$.
With the orientation convention
adopted here, this gives
$n=2\mathcal Q_{\rm C}$.

The same topological relation
extends to continuous nonsingular
textures through smooth
approximation preserving the
boundary condition and the
nonzero chirality.
It therefore characterizes the
topology of the chiral PDW
configuration space independently
of the detailed amplitude and
shear distributions.

\subsection{Topological correspondence between PDW chirality and LC textures}

We now establish the connection
between the two orientation fields
in a full-rank intertwined state.
Consider a texture satisfying
\begin{equation}
\det M(\bm x)\neq0,
\qquad\bm x\in D^2.
\end{equation}
Since
\begin{equation}
\det M=\bm L\cdot\bm C_{\rm P},
\end{equation}
both $\bm L$ and $\bm C_{\rm P}$
remain nonzero throughout the disk.
We can therefore define
\begin{equation}
\hat{\bm n}_{\rm LC}
=\frac{\bm L}{|\bm L|},
\qquad
\hat{\bm n}_{\rm C}
=\frac{\bm C_{\rm P}}{|\bm C_{\rm P}|}.
\end{equation}

The determinant sign
$\chi_{\det}=\operatorname{sgn}(\det M)$
is constant over the connected disk.
The two orientation fields satisfy
\begin{align}
\chi_{\det}
\hat{\bm n}_{\rm C}\cdot
\hat{\bm n}_{\rm LC}
&=
\chi_{\det}
\frac{
\bm C_{\rm P}\cdot\bm L
}{
|\bm C_{\rm P}||\bm L|
}\\
&=
\frac{|\det M|}
{|\bm C_{\rm P}||\bm L|}>0.
\end{align}
Thus, the PDW chirality direction
and the LC orientation have a
strictly positive relative
projection after accounting for
the determinant sign.

We construct an explicit
continuous interpolation:
\begin{equation}
\bm v_s(\bm x)
=(1-s)\hat{\bm n}_{\rm C}(\bm x)
+s\chi_{\det}
\hat{\bm n}_{\rm LC}(\bm x),
\qquad0\leq s\leq1.
\end{equation}
Its squared norm is
\begin{align}
|\bm v_s|^2
={}&(1-s)^2+s^2\\
&+2s(1-s)\chi_{\det}
\hat{\bm n}_{\rm C}\cdot
\hat{\bm n}_{\rm LC}\\
&\geq(1-s)^2+s^2
\geq\frac12.
\end{align}
The interpolation remains nonzero
for every $s$ and every point
of the disk.

We can therefore define the
normalized family
\begin{equation}
\bm h_s(\bm x)
=\frac{\bm v_s(\bm x)}
{|\bm v_s(\bm x)|}.
\end{equation}
Its endpoints satisfy
\begin{equation}
\bm h_0=\hat{\bm n}_{\rm C},
\qquad
\bm h_1=\chi_{\det}
\hat{\bm n}_{\rm LC}.
\end{equation}

The prescribed boundary condition
gives
\begin{equation}
\hat{\bm n}_{{\rm C},\infty}
=
\chi_{\det}
\hat{\bm n}_{{\rm LC},\infty}.
\end{equation}
The interpolation therefore
preserves the boundary orientation.
It defines a homotopy between
the two maps
\begin{equation}
\hat{\bm n}_{\rm C},\quad
\chi_{\det}\hat{\bm n}_{\rm LC}
:S^2\longrightarrow S^2.
\end{equation}

Homotopic sphere maps have the
same degree. Consequently,
\begin{equation}
\mathcal Q[\hat{\bm n}_{\rm C}]
=
\mathcal Q[
\chi_{\det}\hat{\bm n}_{\rm LC}
],
\end{equation}
where
\begin{equation}
\mathcal Q[\hat{\bm n}]
=\frac1{4\pi}
\int_{D^2}d^2x\,
\hat{\bm n}\cdot
\left(
\partial_x\hat{\bm n}
\times\partial_y\hat{\bm n}
\right).
\end{equation}

For $\chi_{\det}=\pm1$,
\begin{align}
\mathcal Q[
\chi_{\det}\hat{\bm n}_{\rm LC}
]
&=\chi_{\det}^3
\mathcal Q[\hat{\bm n}_{\rm LC}]\\
&=\chi_{\det}\mathcal Q_{\rm LC}.
\end{align}
The full-rank condition therefore
establishes the topological relation
\begin{equation}
\label{eq:VII_charge_correspondence}
\boxed{
\mathcal Q_{\rm C}
=\chi_{\det}\mathcal Q_{\rm LC}.
}
\end{equation}
Combining this result with
Eq.~\eqref{eq:VII_vorticity_degree}
gives
\begin{equation}
\boxed{
\mathcal Q_{\rm LC}
=\chi_{\det}\frac n2.
}
\end{equation}

This derivation applies to continuous
full-rank textures with general
spatial variations of the PDW and
LC amplitudes and shear components.

Within the fixed-shape frame theory,
the matrix takes the form
\begin{equation}
M=
\operatorname{diag}
(m_{\rm P},m_{\rm P},m_{\rm L})R,
\end{equation}
with
\begin{equation}
\bm a=m_{\rm P}\bm t_1,
\qquad
\bm b=m_{\rm P}\bm t_2,
\qquad
\bm L=m_{\rm L}\hat{\bm n}_{\rm LC}.
\end{equation}
The orthonormality of the rows
implies
\begin{equation}
\bm t_1\times\bm t_2
=\chi_{\det}\hat{\bm n}_{\rm LC}.
\end{equation}
Thus,
\begin{equation}
\bm C_{\rm P}
=\chi_{\det}m_{\rm P}^2
\hat{\bm n}_{\rm LC},
\qquad
|\bm C_{\rm P}|=m_{\rm P}^2.
\end{equation}
In this fixed-shape description,
the PDW chirality and LC directions
are pointwise related.
For general full-rank deformations,
their topological charges remain
linked by
Eq.~\eqref{eq:VII_charge_correspondence}.

For a full-rank PDW vortex with
vorticity $n=2$, the skyrmion
charges satisfy
\begin{equation}
\mathcal Q_{\rm C}=1,
\qquad
\mathcal Q_{\rm LC}=\chi_{\det}.
\end{equation}
A continuous sphere map with
nonzero degree covers the entire
target sphere.
Both orientation fields therefore
attain directions opposite to
their far-field orientations:
\begin{equation}
\begin{aligned}
\hat{\bm n}_{\rm C}(\bm x_{\rm C})
&=-\hat{\bm n}_{{\rm C},\infty},\\
\hat{\bm n}_{\rm LC}(\bm x_{\rm L})
&=-\hat{\bm n}_{{\rm LC},\infty},
\end{aligned}
\end{equation}
for some points
$\bm x_{\rm C},\bm x_{\rm L}\in D^2$.
These orientation reversals provide
a characteristic signature of
the skyrmion textures.
Their spatial locations are
determined by the detailed
configuration.

The two topological relations
have distinct requirements.
The relation
$\mathcal Q_{\rm C}=n/2$
follows from nonzero PDW chirality
throughout the disk and the
prescribed boundary condition.
The correspondence
$\mathcal Q_{\rm C}
=\chi_{\det}\mathcal Q_{\rm LC}$
additionally follows from the
full-rank condition.

For even vorticity, the topology
admits both continuous full-rank
textures and configurations with
local rank reduction.
Their energetic selection is
determined by the Ginzburg--Landau
free energy.
These results establish the
topological foundation for the
vortex configurations examined
in Sec.~VIII.

\section{Vortex ansatz, equations, and numerical methods}

We present the vortex configurations and numerical calculations
underlying Fig.~3 of the main text. Building on the topological
results of Sec.~VII, we construct a full-rank vortex with
vorticity $n=2$ and a rank-reducing vortex with $n=1$.
We further evaluate their variational energies and verify
the numerical results against the analytical expressions.

Throughout this section, we use the Landau parameters
$r=-0.5$, $|\lambda|=0.6$, $u=0.2$, $v=0.3$, $w=0.12$,
$K=1$, and $\gamma_4=0.03$. The corresponding uniform
full-rank minimum is
$(m_{\rm P},m_{\rm L})=(0.574648,0.569614)$, with
phase stiffness $\rho_s=0.660440$ and rigid locking
length $L_{\rm lock}^{(0)}=8.81119a_0$.
We take $a_0=1$ in the numerical calculations.

\subsection{Explicit full-rank double-vortex configuration}

We first construct a continuous full-rank texture
with PDW vorticity $n=2$.
The reference frame for the CFP configuration is
\begin{equation}
\label{eq:R0}
R_0=
\begin{pmatrix}
1/\sqrt2&1/\sqrt2&0\\
-1/\sqrt6&1/\sqrt6&-2/\sqrt6\\
-1/\sqrt3&1/\sqrt3&1/\sqrt3
\end{pmatrix},
\qquad \det R_0=1.
\end{equation}
We introduce a unit quaternion
\begin{equation}
q=
\left(
\sin\beta\cos\theta_{\rm az},
\cos\beta,
0,
\sin\beta\sin\theta_{\rm az}
\right),
\end{equation}
in scalar-first convention, where
$\beta=\beta(\varrho)$ depends on the radial coordinate
$\varrho$ and $\theta_{\rm az}$ is the spatial azimuthal angle.
Let $R(q)\in\SO(3)$ denote the corresponding rotation.
The order-parameter matrix is
\begin{equation}
M(\varrho,\theta_{\rm az})
=
\operatorname{diag}(m_{\rm P},m_{\rm P},m_{\rm L})
R(q)R_0.
\end{equation}
The radial profile satisfies
$\beta(0)=0$ and $\beta(R_c)=\pi/2$,
where $R_c$ characterizes the reconstructed vortex core.
Outside $R_c$, the configuration matches the prescribed
far-field phase winding.

Since $R(q)R_0$ is orthogonal, the singular values
of $M$ remain
$(m_{\rm P},m_{\rm P},m_{\rm L})$ throughout the texture.
In particular,
\begin{equation}
\sigma_{\min}(M)=m_{\rm L}>0.
\end{equation}
The full-rank condition is therefore preserved
throughout the vortex configuration.

At the vortex center and outer core boundary,
the quaternion takes the forms
\begin{equation}
q(0)=(0,1,0,0),
\end{equation}
and
\begin{equation}
q(R_c)=
(\cos\theta_{\rm az},0,0,\sin\theta_{\rm az}),
\end{equation}
respectively. The former is independent of
$\theta_{\rm az}$, while the latter generates
the rotation $R_z(2\theta_{\rm az})$.
Thus, the construction realizes the boundary
condition of a doubly quantized PDW vortex.

The associated LC texture can be expressed
in the rotated mode coordinates
$\hat{\bm n}_{\rm rot}=R_0\hat{\bm n}_{\rm LC}$:
\begin{equation}
\hat{\bm n}_{\rm rot}
=
\left(
\sin2\beta\sin\theta_{\rm az},
\sin2\beta\cos\theta_{\rm az},
-\cos2\beta
\right).
\end{equation}
The LC direction interpolates between
\begin{equation}
\hat{\bm n}_{\rm rot}(0)=(0,0,-1),
\qquad
\hat{\bm n}_{\rm rot}(R_c)=(0,0,1).
\end{equation}
The reversal of the LC orientation
provides an explicit realization of
the skyrmion texture.

To calculate its topological charge,
introduce the spherical angles
\begin{equation}
\Theta=\pi-2\beta(\varrho),
\qquad
\Phi=\frac{\pi}{2}-\theta_{\rm az},
\end{equation}
so that
\begin{equation}
\hat{\bm n}_{\rm rot}
=
(\sin\Theta\cos\Phi,
\sin\Theta\sin\Phi,
\cos\Theta).
\end{equation}
The topological density becomes
\begin{align}
&\hat{\bm n}_{\rm rot}\cdot
(\partial_x\hat{\bm n}_{\rm rot}
\times\partial_y\hat{\bm n}_{\rm rot})
\nonumber\\
&\quad=
\frac{\sin\Theta}{\varrho}
\frac{\partial\Theta}{\partial\varrho}
\frac{\partial\Phi}{\partial\theta_{\rm az}}
\nonumber\\
&\quad=
\frac{2\beta'(\varrho)\sin2\beta(\varrho)}
{\varrho}.
\end{align}
Integrating over the vortex disk gives
\begin{align}
\mathcal Q_{\rm LC}
&=\frac{1}{4\pi}
\int_0^{2\pi}d\theta_{\rm az}
\int_0^{R_c}\varrho\,d\varrho\,
\frac{2\beta'\sin2\beta}{\varrho}
\nonumber\\
&=\frac12[-\cos2\beta]_0^{R_c}
=1.
\end{align}
The constant proper rotation $R_0$
preserves the sphere degree.
Hence this full-rank configuration satisfies
\begin{equation}
n=2,\qquad
\mathcal Q_{\rm LC}=1,
\qquad
\det M=m_{\rm P}^2m_{\rm L}>0,
\end{equation}
in agreement with the topological correspondence
derived in Sec.~VII.
For a general full-rank texture with
$\mathcal Q_{\rm LC}=1$, the LC direction
covers the entire sphere, with the location
of the antipodal orientation determined
by the detailed spatial profile.

We next evaluate the energy of this configuration.
The geometric connection is
\begin{equation}
\mathcal A_{\rm C}
=2\sin^2\beta\,d\theta_{\rm az}.
\end{equation}
Averaging the quartic LC anisotropy over
the azimuthal angle gives
\begin{equation}
\overline{
\sum_\alpha n_{{\rm LC},\alpha}^4-\frac13
}
=
\frac{
\sin^22\beta(1+7\cos^22\beta)
}{6}.
\end{equation}
The angular dependence before averaging
also contains a threefold harmonic proportional to
\begin{equation}
\cos2\beta\sin^32\beta\cos3\theta_{\rm az}.
\end{equation}
This term captures the threefold distortion
induced by the kagome anisotropy.

For a circular profile $\beta(\varrho/R_c)$,
the full-rank variational energy is
\begin{equation}
\label{eq:VIII_double_energy}
\begin{aligned}
E_2^{\rm FR}
={}&4\pi\rho_s\ln\frac{L}{R_c}
+\rho_\perp C_\perp\\
&+\rho_s C_\phi
+\Gamma_{\rm ani}C_VR_c^2,
\end{aligned}
\end{equation}
where $L$ is the outer system size and
$\Gamma_{\rm ani}$ is the anisotropy coefficient
defined in Sec.~IV.
The first term is the far-field phase-gradient energy.
The remaining terms describe the orientational
gradient energy, the geometric connection,
and the anisotropy cost, respectively.

Introducing
$z_{\rm rad}=\varrho/R_c$ and
$\dot\beta=d\beta/dz_{\rm rad}$,
the dimensionless coefficients are
\begin{align}
C_\perp
={}&\pi\int_0^1dz_{\rm rad}
\left(
4z_{\rm rad}\dot\beta^2
+\frac{\sin^22\beta}{z_{\rm rad}}
\right),\\
C_\phi
={}&4\pi\int_0^1dz_{\rm rad}\,
\frac{\sin^4\beta}{z_{\rm rad}},\\
C_V
={}&\frac{\pi}{3}
\int_0^1z_{\rm rad}\,dz_{\rm rad}\,
\sin^22\beta(1+7\cos^22\beta).
\end{align}
The coefficient $C_\phi$ follows from
the geometric connection, while the
outer annulus contributes
$4\pi\rho_s\ln(L/R_c)$.

At fixed radial profile, minimizing
Eq.~\eqref{eq:VIII_double_energy}
with respect to $R_c$ yields
\begin{equation}
R_*^2
=\frac{2\pi\rho_s}{\Gamma_{\rm ani}C_V}.
\end{equation}
This relation describes the balance
between phase-gradient energy and
anisotropy-induced core reconstruction.

In the numerical calculation,
we optimize the core size, radial frame
profile, threefold angular distortion,
and charge-phase configuration.
The optimized full-rank texture has
\begin{equation}
R_*=57.8634a_0.
\end{equation}
To isolate the finite contribution
to the vortex energy, we define
\begin{equation}
\varepsilon_n
=E_n(L)-\pi\rho_sn^2
\ln\frac{L}{a_0}.
\end{equation}
For the optimized double-vortex configuration,
we obtain
\begin{equation}
\varepsilon_2^{\rm FR}=-11.37369.
\end{equation}
The infrared-subtracted energy characterizes
the optimized variational core after removal
of the universal far-field logarithmic term.

For comparison, two unit vortices separated
by a distance $d$ have a relative
far-field contribution
\begin{equation}
\Delta E_{\rm log}
=-2\pi\rho_s\ln\frac{d}{a_0},
\end{equation}
in the regime
$a_{\rm core}\ll d\ll L$.
The complete energy comparison includes
the corresponding finite core contributions.
This separates the topological existence
of the full-rank double-vortex configuration
from the energetic competition among
different vortex arrangements.

\subsection{Unit-vortex radial profile}

We now consider the unit-vortex configuration
shown in Fig.~3(a) of the main text.
We use the radial ansatz
\begin{equation}
M(\varrho,\theta_{\rm az})
=
R_z(\theta_{\rm az})
\operatorname{diag}(F,F,G)R_0,
\end{equation}
where $F=F(\varrho)$ and $G=G(\varrho)$
describe the radial PDW and LC amplitudes.

The corresponding energy functional is
\begin{equation}
\label{eq:VIII_unit_energy}
\begin{aligned}
E_1=2\pi\int_0^R\varrho\,d\varrho
\Bigg\{
&K\left[
(F')^2+\frac{(G')^2}{2}
+\frac{F^2}{\varrho^2}
\right]\\
&+V(F,G)-V(m_{\rm P},m_{\rm L})
\Bigg\},
\end{aligned}
\end{equation}
where $V$ is the reduced homogeneous
potential derived in Sec.~III.
With $u_{\rm red}=u+w/3$ and
$Q=2F^2+G^2$, the Euler--Lagrange
equations are
\begin{align}
&K\left(
F''+\frac{F'}{\varrho}
-\frac{F}{\varrho^2}
\right)
={}F\left(
2r-|\lambda|G
+4u_{\rm red}Q+4vF^2
\right),\\
&K\left(
G''+\frac{G'}{\varrho}
\right)
={}2rG-|\lambda|F^2
+4u_{\rm red}QG+4\left(v+\frac{\gamma_4}{3}\right)G^3.
\end{align}

Regularity at the vortex center requires
\begin{equation}
F(0)=0,\qquad G'(0)=0.
\end{equation}
At the outer numerical boundary, we impose
\begin{equation}
F(60a_0)=m_{\rm P},
\qquad
G(60a_0)=m_{\rm L}.
\end{equation}
The regular solution has
$F(\varrho)\propto\varrho$
near the origin, while $G(0)>0$.
Thus the PDW amplitude vanishes locally,
whereas the LC order remains finite.
The resulting rank reduction illustrates
the odd-vorticity topological constraint
established in Sec.~VII.

The configurations in Fig.~3 of the main text therefore
exhibit two distinct responses to
PDW phase winding.
The unit vortex accommodates its
winding through local suppression
of the PDW amplitude.
The double vortex admits an alternative
full-rank reconstruction through the
rotation of the LC orientation,
carrying skyrmion charge
$\mathcal Q_{\rm LC}=1$.

\end{document}